\documentclass[article,nojss]{jss}
\usepackage{booktabs}
\makeatletter
\newcommand{\figcaptype}{\def\@captype{figure}}% figure caption inside a float
\newcommand{\tabcaptype}{\def\@captype{table}}% table caption inside a float
\makeatother
\usepackage{array}
\author{Marco Ballin\\Istat  \And Giulio Barcaroli \\Independent consultant}
\Plainauthor{Marco Ballin, Giulio Barcaroli}

\title{\proglang{R} Packages for Optimal Stratified Sampling:
  A Comparative Review}
\Plaintitle{R Packages for Optimal Stratified Sampling: A Comparative Review}
\Shorttitle{\proglang{R} Packages for Optimal Stratified Sampling}

\Abstract{
  The optimal design of a stratified sample requires finding the partition
  of the sampling frame and the allocation of the sample that minimise the
  sample size (or cost) while satisfying precision constraints on the target
  estimates.  We review the \proglang{R} packages on CRAN that determine
  optimal stratum boundaries: \pkg{stratification}, \pkg{SamplingStrata},
  \pkg{stratifyR}, \pkg{stratbr} and \pkg{stratvns}, the last of which was
  archived from CRAN in 2025.  Only \pkg{stratification} and
  \pkg{SamplingStrata} anticipate the variance of the target variables
  through a model, only \pkg{SamplingStrata} handles several target variables
  and spatially correlated populations, and these two packages are also the
  most downloaded from the Posit CRAN mirror.  The four available packages are compared on a simulated
  population in which four variables are both target and stratification
  variables, and all the partitions are evaluated with the same multivariate
  allocation and integer sample sizes.  With two to four target variables,
  the genetic algorithm of \pkg{SamplingStrata}, which stratifies on all the
  targets simultaneously, gave the smallest samples in all the cases
  considered: the best univariate method, even with the most favourable
  target chosen ex post as stratification variable, required about twice as
  many units with two targets and six to nine times as many with three and
  four targets.  With a single target variable, the genetic algorithm and the
  univariate algorithms gave similar sample sizes with 10 and 15 strata,
  whereas with 20 strata the Kozak algorithm of \pkg{stratification}
  required 14\% fewer units.  Across 20 random seeds, every run of the
  genetic algorithm gave a smaller sample than every run of the Kozak
  algorithm with several targets, whereas with a single target the Kozak
  algorithm gave smaller samples on average.
}

\Plainkeywords{stratified sampling, optimal stratification, optimal
  allocation, genetic algorithm, Lavallee-Hidiroglou method, Kozak algorithm,
  Bethel allocation, multivariate optimisation, R}

\Address{
  Marco Ballin\\
  Italian National Institute of Statistics (Istat)\\
  E-mail: \email{ballin@istat.it}\\
  \\
  Giulio Barcaroli\\
  Independent consultant\\
  E-mail: \email{gbarcaroli@gmail.com}\\
}

\begin{document}

\maketitle

\newpage
%% ============================================================================
\section{Introduction}
\label{sec:intro}
%% ============================================================================

The design of an efficient stratified sample is a classical problem in survey
statistics.  The objective is to determine both the boundaries that
partition the sampling frame into mutually exclusive and exhaustive strata
and the allocation of the sample across those strata, in such a way that a
well-defined optimality criterion is satisfied.  The most common
formulation seeks the minimum overall sample size (or cost) subject to upper
bounds on the coefficients of variation (CVs) of the estimators of a set of
target variables; the dual formulation seeks the maximum precision for a
given sample size.

When only one target variable is of interest and it coincides with, or is
well approximated by, the stratification variable (the univariate case), the
problem has been studied extensively since the work of
\citet{DaleniusHodges1959}, \citet{Sethi1963} and
\citet{LavalleeHidiroglou1988}, and efficient algorithms are available.  The
multivariate case---in which precision constraints must be satisfied
simultaneously for several target variables, possibly in several domains,
using one or more stratification variables---is inherently more difficult
because a single stratification must balance competing objectives.  No
closed-form solution is available in general, and one has to resort to
heuristic or metaheuristic optimisation methods
\citep{KeskinturkEr2007, BallinBarcaroli2013}.

The \proglang{R} environment \citep{R} offers several packages that address
the determination of optimal stratum boundaries.  A systematic search of
CRAN (Section~\ref{sec:search}) identifies five of them:
\pkg{stratification} \citep{stratification, BaillargeonRivest2011},
\pkg{SamplingStrata} \citep{SamplingStrata, Barcaroli2014},
\pkg{stratifyR} \citep{stratifyR, ReddyKhan2020},
\pkg{stratbr} \citep{stratbr, Brito2019} and
\pkg{stratvns} \citep{stratvns, Brito2021}; the last one, however, was
archived from CRAN in January 2025 and can no longer be installed from CRAN.
They differ considerably in the optimisation problem they solve, in the
algorithms they implement and in the complexity of the problems they can
handle.  This paper reviews the packages, assesses their diffusion on the
basis of CRAN download statistics and compares the four packages currently
available.  The comparison is designed so that all the methods have access to the same
information and all the partitions are evaluated with the same allocation
method, and it assesses how the relative performance of the packages depends
on the number of target variables and on their correlation with each
other.

The paper is organised as follows.  Section~\ref{sec:optdes} defines the
optimal stratified sampling problem.  Section~\ref{sec:packages} describes
how the packages were identified and illustrates the features of each of
them.  Section~\ref{sec:popularity} analyses their popularity in terms of
CRAN downloads.  Section~\ref{sec:comparison} presents the empirical
comparison of the four available packages under four scenarios that differ
in the number and correlation of the target variables.
Section~\ref{sec:conclusions} discusses the results and concludes.

%% ============================================================================
\section{Optimal design of stratified sampling}
\label{sec:optdes}
%% ============================================================================

Let $U = \{1, \ldots, N\}$ be a finite population of $N$ units.  A
stratification of $U$ is a partition into $H$ non-overlapping, exhaustive
strata $U_1, \ldots, U_H$ with sizes $N_1, \ldots, N_H$.  In stratified
simple random sampling without replacement \citep{Cochran1977}, a simple random sample of
size $n_h$ is drawn independently in each stratum $h$ ($h = 1, \ldots, H$).
For a target variable $Y$ with population mean $\bar{Y}$, the variance of
the stratified estimator $\bar{y}_{st} = \sum_h (N_h/N)\,\bar{y}_h$ is
\begin{equation}
  \label{eq:var}
  \VAR(\bar{y}_{st}) = \sum_{h=1}^{H} \left(\frac{N_h}{N}\right)^2
  \left(1 - \frac{n_h}{N_h}\right) \frac{S_{h}^2}{n_h},
  \qquad
  \mathrm{CV}(\bar{y}_{st}) = \frac{\sqrt{\VAR(\bar{y}_{st})}}{|\bar{Y}|},
\end{equation}
where $S_h^2 = \sum_{k \in U_h} (y_k - \bar{Y}_h)^2/(N_h - 1)$ is the
population variance of $Y$ in stratum $h$ (for $N_h > 1$; take-all strata,
with $n_h = N_h$, contribute zero) and $\bar{Y} \neq 0$.  Note that
\pkg{SamplingStrata} computes the stratum variances with divisor $N_h$; in
Section~\ref{sec:comparison} all the designs are evaluated with
Equation~\ref{eq:var} and integer allocations.

The \emph{optimal stratification problem} is the following: given a set of
target variables $Y_1, \ldots, Y_J$ and corresponding precision constraints
$\mathrm{CV}_j^{*}$ ($j = 1, \ldots, J$), find the partition of $U$---usually
obtained by cutting the range of one or more auxiliary variables $X$
available in the frame---and the allocation $n_1, \ldots, n_H$ that minimise
the total sample size $n = \sum_{h} n_h$ (or, more generally, the cost
$C = \sum_h c_h n_h$) subject to $\mathrm{CV}(\bar{y}_{j,st}) \le
\mathrm{CV}_j^{*}$ for every $j$.  For a given partition, the optimal
allocation under several constraints is a convex problem that can be solved
with the algorithm of \citet{Bethel1989} and \citet{Chromy1987}; for $J = 1$
and no cost differences it reduces to the Neyman allocation
\citep{Cochran1977} (with a continuous solution proportional to $N_h S_h$;
minimum stratum sizes, take-all strata and integer allocations require
further constraints).  The difficult part of the problem is therefore the
search over the space of partitions.  Except for complete enumeration, which
is feasible only for small problems, the algorithms reviewed below are
heuristics: they return the best solution found, with no guarantee of
global optimality.

A possible definition of ``best stratification'' is thus the partition of
the sampling frame that ensures the minimum sample cost under the condition
of satisfying the precision constraints or, conversely, that maximises the
precision of the target estimates under budget constraints.  In the
univariate case, when the stratification
variable is also the target variable ($Y = X$), the problem is amenable to
exact or near-exact algorithms.  When the target variables differ from the
stratification variable, or when $J > 1$, the boundaries that are optimal for
$X$ are not necessarily optimal for the $Y_j$, and the joint determination of
boundaries and allocation becomes substantially harder.

%% ============================================================================
\section[R packages for optimal stratification]{\proglang{R} packages for
  optimal stratification}
\label{sec:packages}
%% ============================================================================

%% ----------------------------------------------------------------------------
\subsection{Identification of the packages}
\label{sec:search}
%% ----------------------------------------------------------------------------

To verify that the set of packages under review is exhaustive, CRAN was
searched (November 2026) through the package metadata indexed by the
\proglang{R}-universe CRAN mirror, using the terms ``stratification'',
``stratum'', ``strata boundaries'' and ``stratified sampling optimal'', and
the results were cross-checked against the CRAN package pages.  We retained
the packages whose main purpose is the determination of optimal stratum
boundaries on a sampling frame for design-based estimation.  Five packages
meet this criterion: \pkg{stratification}, \pkg{SamplingStrata},
\pkg{stratifyR}, \pkg{stratbr} and \pkg{stratvns}.  However, \pkg{stratvns} was
\emph{archived from CRAN on 2025-01-26}, because it depended on the package
\pkg{MultAlloc} \citep{MultAlloc}, which had been archived in turn, and it can no longer be
installed from CRAN.  It is described below for completeness, but it is
excluded from the analysis of downloads (Section~\ref{sec:popularity}) and
from the empirical comparison (Section~\ref{sec:comparison}), which
therefore concern the four packages currently available:
\pkg{stratification}, \pkg{SamplingStrata}, \pkg{stratifyR} and
\pkg{stratbr}.  Archived packages are otherwise not considered:
\pkg{stratvns} is described because it was available on CRAN until 2025,
whereas the packages archived earlier (see below) are only mentioned.

The search also returned a number of related packages that were not
retained, for the following reasons:
\begin{itemize}
\item \pkg{GA4Stratification} \citep{GA4Stratification}, which implemented
  the genetic algorithm of \citet{KeskinturkEr2007} for univariate stratum
  boundaries, was archived from CRAN on 2017-12-19; \pkg{RcmdrPlugin.sampling}
  \citep{RcmdrPluginsampling},
  which offered allocation tools for given strata, was archived on
  2022-06-20.
\item \pkg{optimStrat} \citep{optimStrat} is intended to assist in the
  choice of a sampling strategy under a superpopulation model; its function
  \code{stratify()} forms strata with the cumulative root frequency rule, but
  boundary optimisation is not the purpose of the package.
\item \pkg{AutoStrataK} \citep{AutoStrataK}, first published in June 2026,
  forms strata by clustering and does not optimise the boundaries with
  respect to precision constraints on target variables; it was released too
  recently to be included in the analysis of downloads.
\item \pkg{optimall} \citep{optimall}, \pkg{stratallo} \citep{stratallo},
  \pkg{R2BEAT} \citep{R2BEAT} and \pkg{PracTools} \citep{PracTools} deal
  with sample size and allocation for \emph{given} strata (including
  multi-wave, multi-domain and multistage designs), not with the
  construction of the strata.
\item Packages for spatial or landscape stratification, such as
  \pkg{spcosa} \citep{spcosa}, \pkg{rassta} \citep{rassta} and \pkg{sgsR}
  \citep{sgsR}, and packages that use ``strata'' in the sense of
  observational studies, clinical trials or machine-learning data splitting
  address different problems.
\end{itemize}

To check whether relevant tools exist outside \proglang{R}, a search was
also carried out (November 2026) for software for optimal stratification in
\proglang{Python}, \proglang{Stata}, \proglang{SAS}, \proglang{MATLAB} and
\proglang{Julia}, using web search engines and the main software
repositories.  No maintained and documented package comparable to those
available on CRAN was found.  In \proglang{Stata}, a user-written command,
\code{optbounds}, implementing the dynamic programming approach of
\citet{KhanNandAhmad2008} for a single variable, was presented at the 2012
\proglang{Stata} Conference \citep{Miller2012}, but we found no evidence of its
distribution through the Statistical Software Components (SSC) archive; the
official \code{svy} commands analyse data from given strata.  In
\proglang{SAS}, the \code{SURVEYSELECT} procedure performs allocation
(proportional, Neyman or optimal) and selection within given strata, but
does not construct the strata.  For spatial populations, the Ospats method
of \citet{deGruijter2015}, which optimises the stratification of a spatial
grid using predictions with error, is available as \proglang{Julia} and
\proglang{MATLAB} scripts and as an \proglang{R} package distributed only
through GitHub.  No \proglang{Python} library constructing optimal stratum
boundaries was found, and the algorithms proposed in the recent
methodological literature on joint stratification and allocation (e.g., the
grouping genetic algorithm of \citealp{OLuing2019}) do not appear to have
been released as maintained software.  These statements refer to the
repositories and search engines we could query; since some repositories
cannot be queried systematically, we cannot exclude the existence of small,
undocumented scripts.  The selection
criterion adopted in this paper is therefore that the packages be actually
available and documented, as are those distributed through CRAN.

Table~\ref{tab:packages} summarises the key features of the five packages.
They differ along several dimensions: the optimisation algorithm, the number
of target variables handled simultaneously, the objective function, whether
the number of strata is an input or is optimised, the allocation method
coupled with the boundaries, the possibility of anticipating the variance of
the target variables through a model, and the treatment of spatially
correlated populations.

\begin{table}[t!]
\centering
\footnotesize
\setlength{\tabcolsep}{3pt}
\begin{tabular}{@{}l>{\raggedright}p{1.5cm}
  >{\raggedright}p{2.6cm}c>{\raggedright}p{2.2cm}c
  >{\raggedright}p{1.7cm}cc@{}}
\toprule
Package & Version (date) & Algorithm & $J$ & Objective & $H$ & Allocation
  & AV & Sp. \\
\midrule
\pkg{stratification} & 2.2-7 (2022-04-06) &
  Generalised Lavall\'ee-\hspace{0pt}Hidiroglou (Sethi or Kozak); cumulative
  $\sqrt{f}$ rule; geometric rule &
  1 & min $n$ s.t.\ CV, or min CV s.t.\ $n$ & Fixed &
  Power allocation (incl.\ Neyman, proportional) & Yes & No \\
\pkg{SamplingStrata} & 1.6 (2026-11-27) &
  Genetic algorithm on atomic strata or on continuous $X$ &
  $\ge 1$ & min $n$ (cost) s.t.\ CVs, by domain & Output$^a$ &
  Bethel-Chromy & Yes & Yes \\
\pkg{stratifyR} & 2.1-0 (2026-11-13) &
  Dynamic programming on a fitted distribution or on the data;
  COBYLA; DIRECT-L &
  1 & min Neyman variance s.t.\ $n$ (or cost) & Fixed & Neyman & No & No \\
\pkg{stratbr} & 1.2 (2017-05-26) &
  Biased random-key genetic algorithm &
  1 & min CV s.t.\ $n$ & Fixed & Optimal integer allocation & No & No \\
\pkg{stratvns}$^b$ & 1.1 (2020-07-09) &
  Variable neighbourhood search; complete enumeration &
  1 & min $n$ s.t.\ CV & Fixed & Optimal integer allocation & No & No \\
\bottomrule
\multicolumn{9}{@{}p{\linewidth}@{}}{\scriptsize $^a$ With
  \code{optimStrata(method = "atomic")} the number of strata is an output of
  the optimisation; with \code{method = "continuous"} the user sets the
  (maximum) number of strata and the solution may have fewer.
  $^b$ Archived from CRAN on 2025-01-26; no longer installable from CRAN.}
\end{tabular}
\caption{Key features of the \proglang{R} packages for optimal
  stratification.  $J$: number of target variables; $H$: number of strata;
  AV: anticipated variance of the target variables through a model linking
  them to the stratification variable(s); Sp.: treatment of spatially
  correlated populations.  Version and date refer to the latest release on
  CRAN (CRAN archive for \pkg{stratvns}); the versions used in
  Section~\ref{sec:comparison} are given in the Computational details.}
\label{tab:packages}
\end{table}

%% ----------------------------------------------------------------------------
\subsection[The stratification package]{The \pkg{stratification} package}
\label{sec:strat}
%% ----------------------------------------------------------------------------

The \pkg{stratification} package \citep{stratification}, maintained by
Louis-Paul Rivest and Sophie Baillargeon, performs univariate stratification
of survey populations \citep{BaillargeonRivest2011}.  Its core function,
\code{strata.LH()}, implements a generalisation of the
\citet{LavalleeHidiroglou1988} method \citep{Rivest2002,
BaillargeonRivest2009} that searches for the boundaries on a single
stratification variable $X$ minimising either the total sample size needed
to reach a target CV or the CV attainable with a given total sample size.
Two search algorithms are available through the argument \code{algo}: the
iterative algorithm of \citet{Sethi1963}, as in the original
Lavall\'ee-Hidiroglou proposal, and the random search algorithm of
\citet{Kozak2004}, which is the default and is generally more robust.  The
Kozak algorithm repeatedly perturbs one boundary at a time, accepts the
change if it reduces the objective, stops after a given number of iterations
without improvement, and is restarted several times (arguments
\code{rep} and \code{trymany} of \code{algo.control}) to reduce the risk of
local minima.  The ``generalised'' method can take into account a
discrepancy between the stratification variable and the survey variable
through a model (argument \code{model}: log-linear with mortality,
heteroscedastic linear, or random replacement), an anticipated non-response
rate, a take-all stratum for the largest units, a take-none stratum for the
smallest units and a certainty stratum of units that must be included in the
sample.  The allocation is determined by a family of power allocation rules
(parameters \code{q1}, \code{q2}, \code{q3}) that includes Neyman, optimal
and proportional allocation.  The package also implements the cumulative
root frequency rule of \citet{DaleniusHodges1959} (\code{strata.cumrootf()})
and the geometric rule of \citet{GunningHorgan2004} (\code{strata.geo()}),
and computes sample size, allocation and anticipated CV for user-given
boundaries (\code{strata.bh()}).  Several benchmark populations
(\code{UScities}, \code{UScolleges}, \code{USbanks}, \code{Debtors},
\code{Sweden}, \code{MRTS}) are distributed with the package.  The objective
function is always computed on a single variable: multiple target variables
can only be handled indirectly, as discussed in
Section~\ref{sec:comparison}.

%% ----------------------------------------------------------------------------
\subsection[The SamplingStrata package]{The \pkg{SamplingStrata} package}
\label{sec:samplingstrata}
%% ----------------------------------------------------------------------------

The \pkg{SamplingStrata} package \citep{SamplingStrata} addresses the
multivariate and multi-domain problem \citep{BallinBarcaroli2013,
Barcaroli2014, BallinBarcaroli2020}.  It finds the stratification of a
sampling frame that minimises the sample cost while satisfying precision
constraints (CVs) on any number of target variables, set separately for each
estimation domain.  The search over partitions is performed by a genetic
algorithm (adapted from the \pkg{genalg} package; \citealp{genalg}): each candidate partition
is evaluated by the minimum cost allocation that satisfies all the
constraints, computed with the Bethel-Chromy algorithm \citep{Bethel1989,
Chromy1987} (function \code{bethel()}), so that boundaries and allocation are
determined jointly.  Two representations of the problem are available
through \code{optimStrata()}.  In the \code{"atomic"} method, the frame is
first partitioned into ``atomic strata'' given by the cross-classification of
categorical (or categorised) stratification variables, and the genetic
algorithm searches for the best aggregation of atomic strata; the number of
strata is then an output of the optimisation.  In the \code{"continuous"}
method, the algorithm searches directly for the cut-points of one or more
continuous stratification variables, given a (maximum) number of strata.
With several stratification variables, each variable has its own $H - 1$ cut
points, and a unit is assigned to the stratum given by the \emph{maximum},
over the variables, of the index of the interval in which it falls (a unit
equal to a cut point falls in the upper interval): the strata are therefore
nested ``staircase'' regions rather than the cross-classification of the
intervals.  The genetic algorithm can be initialised with suggested
solutions.  For the \code{"continuous"} method these must be given as two
vectors of cut points, built by the function \code{prepareSuggestion()}.
Up to version~1.5 this function translated a $k$-means solution, and the
translation was approximate, because the $k$-means clusters are computed on
the target variables and cannot in general be represented as staircase
regions of the stratification variables.  In version~1.6 the function has
been rewritten so that it builds the suggested solutions directly in the
space of the stratification variables: one from a one-dimensional $k$-means
applied separately to each stratification variable, and one from the
cumulative root frequency rule applied to a single variable (by default, the
one with the highest mean absolute correlation with the target variables),
the other variables being made inactive.  A \code{"spatial"} method extends the evaluation of the precision to the case
in which the target variables are spatially autocorrelated
\citep{BallinBarcaroli2020}.  Because the target variables are generally not
available in the frame, their means and variances in the strata can be
anticipated from proxy variables or from models (with heteroscedastic
residual variance), and the variability of the anticipated values can be
taken into account.  The package also provides initial solutions from
$k$-means clustering (\code{KmeansSolution()}, \code{KmeansSolution2()})
that suggest the number of strata and speed up convergence, functions to
inspect the solution (\code{summaryStrata()}, \code{expected\_CV()},
\code{plotStrata2d()}), to evaluate it by simulation (\code{evalSolution()}),
to adjust the sample size to a given budget (\code{adjustSize()}), and to
select the sample (\code{selectSample()}, \code{selectSampleSystematic()},
\code{selectSampleSpatial()}).

%% ----------------------------------------------------------------------------
\subsection[The stratifyR package]{The \pkg{stratifyR} package}
\label{sec:stratifyr}
%% ----------------------------------------------------------------------------

The \pkg{stratifyR} package \citep{stratifyR} determines optimum strata
boundaries and sample sizes for a single study variable under Neyman
allocation, for a fixed number of strata and a fixed total sample size
\citep{ReddyKhan2020}.  The method of \citet{KhanNandAhmad2008} formulates
the choice of the boundaries as a mathematical programming problem that
minimises the Neyman objective $\sum_h W_h S_h$ and solves it by dynamic
programming on the distribution of the stratification variable.  In
\code{strata.data()} this distribution is fitted to the data, choosing by
AIC among ten continuous families (normal, log-normal, gamma, Weibull,
exponential, Cauchy, uniform, Pareto, triangular and right-triangular),
whereas \code{strata.distr()} works on a distribution specified by the user
and can therefore be used when only the parameters of the population are
known.  Version 2.0 keeps dynamic programming as the default solver and adds
an exact dynamic programming solver operating on the sorted data (optionally
with finite population correction and a take-all stratum), a multi-start
COBYLA/BOBYQA solver and a DIRECT-L global search, as well as a
cost-constrained allocation, a function to compare the efficiency of
alternative designs (\code{compare\_designs()}) and a \pkg{shiny}
\citep{shiny} application (\code{stratifyRApp()}).  The package is univariate: the
objective function refers to one variable only.

%% ----------------------------------------------------------------------------
\subsection[The stratbr package]{The \pkg{stratbr} package}
\label{sec:stratbr}
%% ----------------------------------------------------------------------------

The \pkg{stratbr} package \citep{stratbr} implements the approach of
\citet{Brito2019} for the one-dimensional stratification problem.  Given the
number of strata $H$, the total sample size $n$ and a minimum sample size per
stratum, the function \code{stratbr()} searches for the boundaries that
minimise the variance (reported as the CV) of the estimator of the total of
the stratification variable.  The search is carried out by a biased
random-key genetic algorithm \citep{GoncalvesResende2011}, whose parameters
(population size, number of generations, proportions of elite and mutant
individuals, crossover probability) can be set by the user, with optional
parallel computation.  Each candidate set of boundaries is evaluated with the
optimal integer allocation of \citet{Brito2015}, so that, as stressed by the
authors, a global optimum of the boundaries corresponds to a global optimum
of both boundaries and allocation (the search itself, being heuristic, does
not guarantee that the global optimum of the boundaries is reached).  A take-all stratum can be requested.  On
27 test populations \citet{Brito2019} report results equivalent to those of
the Kozak algorithm and better than those of approximation-based methods.
The package depends on \pkg{stratification}, \pkg{Rglpk} \citep{Rglpk} and
\pkg{snowfall} \citep{snowfall},
and has not been updated on CRAN since 2017.

%% ----------------------------------------------------------------------------
\subsection[The stratvns package]{The \pkg{stratvns} package}
\label{sec:stratvns}
%% ----------------------------------------------------------------------------

The \pkg{stratvns} package \citep{stratvns}, by the same research group,
addresses the dual univariate problem: given the number of strata $L$ and a
target CV, the function \code{STRATVNS()} searches for the boundaries that
minimise the total sample size, with a minimum sample size per stratum.  The
search is based on the variable neighbourhood search metaheuristic
\citep{HansenMladenovic2001}, combined with an exact method for the
allocation, along the lines of \citet{Brito2021}; the user controls the
number of starts, the neighbourhood structure, the maximum computing time
and the parallel execution of independent runs.  The function
\code{STRATENUM()} enumerates all the feasible solutions on the integer
formulation of \citet{Brito2015} and returns the global optimum, which is
feasible only for small populations and few strata and is useful to assess
the quality of the heuristic.  As noted above, \pkg{stratvns} was archived
from CRAN on 2025-01-26 and is no longer available for installation from
CRAN; for this reason it is not considered in the rest of the paper.

%% ----------------------------------------------------------------------------
\subsection{Anticipated variance and spatial sampling}
\label{sec:features}
%% ----------------------------------------------------------------------------

Two features distinguish the packages beyond the optimisation algorithm.
The first is the treatment of the \emph{anticipated variance}.  In practice
the target variables $Y_j$ are not observed in the frame: the stratum
variances $S_{jh}^2$ entering Equation~\ref{eq:var} must be anticipated from
the stratification variable $X$.  An imperfect relationship between $X$ and
$Y_j$ can change the optimal boundaries, and the marginal correlation between
the two does not, by itself, determine them.
Only \pkg{stratification} and \pkg{SamplingStrata} address this issue
explicitly.  In \pkg{stratification}, the argument \code{model} of
\code{strata.LH()} specifies a superpopulation model for the discrepancy
between $X$ and the survey variable (log-linear with mortality,
heteroscedastic linear, or random replacement), and the boundaries,
allocation and CV are computed on the anticipated moments of $Y$ under that
model \citep{BaillargeonRivest2011}; the model refers, however, to a single
survey variable.  In \pkg{SamplingStrata}, a (linear or log-linear,
heteroscedastic) model can be specified for each target variable through the
argument \code{model} of \code{optimStrata()}, and the anticipated variance
of every target enters the Bethel allocation used to evaluate each candidate
partition \citep{BallinBarcaroli2020}.  \pkg{stratifyR} and \pkg{stratbr}
optimise an objective computed on the stratification variable
itself (or on a distribution fitted to it, in the case of \pkg{stratifyR}),
with no model linking it to the target variables.

The second feature is the treatment of \emph{spatially correlated}
populations, which is relevant, for instance, for agricultural,
environmental and soil surveys in which the units are geo-referenced.  Only
\pkg{SamplingStrata} offers it: with \code{optimStrata(method = "spatial")}
(and the companion functions \code{buildFrameSpatial()},
\code{KmeansSolutionSpatial()} and \code{selectSampleSpatial()}) the
anticipated variance includes, besides the model variance, the covariance
induced by spatial autocorrelation among the units, so that the spatial
structure can be exploited to obtain more efficient strata
\citep{BallinBarcaroli2020}.  None of the other packages provides an
equivalent functionality.

%% ============================================================================
\section{Popularity of the packages: CRAN downloads}
\label{sec:popularity}
%% ============================================================================

\begin{figure}[p]
\centering
\tabcaptype
\begin{tabular}{@{}lrrrrrr@{}}
\toprule
 & \multicolumn{2}{c}{2024-11-08 to 2025-11-07} &
   \multicolumn{2}{c}{2025-11-08 to 2026-11-07} &
   \multicolumn{2}{c}{Two years} \\
\cmidrule(lr){2-3}\cmidrule(lr){4-5}\cmidrule(l){6-7}
Package & Total & Per day & Total & Per day & Total & \% \\
\midrule
\pkg{stratification} & 11\,262 & 30.9 & 10\,097 & 27.7 & 21\,359 &  49.3 \\
\pkg{SamplingStrata} &  7\,430 & 20.4 &  5\,543 & 15.2 & 12\,973 &  29.9 \\
\pkg{stratifyR}      &  2\,132 &  5.8 &  2\,720 &  7.5 &  4\,852 &  11.2 \\
\pkg{stratbr}        &  1\,954 &  5.4 &  2\,207 &  6.0 &  4\,161 &   9.6 \\
\midrule
Total                & 22\,778 & 62.4 & 20\,567 & 56.3 & 43\,345 & 100.0 \\
\bottomrule
\end{tabular}
\caption{CRAN downloads (\proglang{RStudio}/Posit mirror) of the packages
  available on CRAN, 2024-11-08 to 2026-11-07 (two years of 365 days).
  Source: \pkg{cranlogs}.}
\label{tab:downloads}

\vspace{1.5em}
\figcaptype
\includegraphics[width=0.85\textwidth]{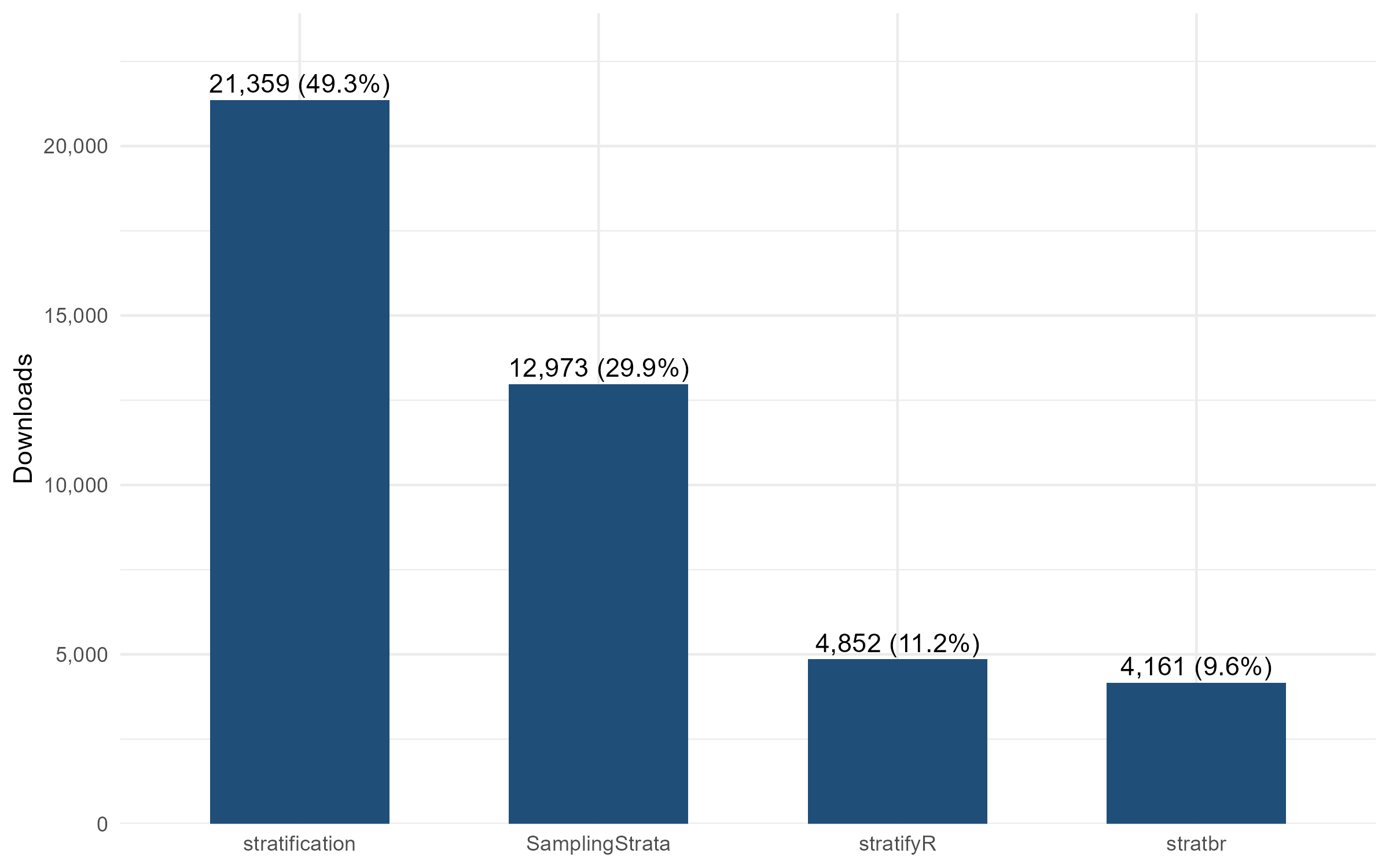}
\caption{Total CRAN downloads (\proglang{RStudio}/Posit mirror) of the four
  packages available on CRAN, 2024-11-08 to 2026-11-07 (absolute values and
  percentages).}
\label{fig:downloadsbar}
\end{figure}

Download counts are an imperfect but readily available indicator of the
diffusion of an \proglang{R} package.  The daily downloads of the four
packages from the \proglang{RStudio} (now Posit) CRAN mirror
were retrieved with the package \pkg{cranlogs} \citep{cranlogs} on
2026-11-13, up to 2026-11-07.  Table~\ref{tab:downloads} reports the
totals for the last two years, from 2024-11-08 to 2026-11-07, and for each
of the two years, together with the mean daily downloads, and
Figure~\ref{fig:downloadsbar} displays the two-year totals.

\pkg{stratification} is the most downloaded package, with 21\,359
downloads (49.3\% of the total), followed by \pkg{SamplingStrata} with
12\,973 (29.9\%).  Together they account for 79.2\% of the downloads, while
\pkg{stratifyR} (11.2\%) and \pkg{stratbr} (9.6\%) follow at a distance:
\pkg{stratification} is downloaded about 4.4 times as often as
\pkg{stratifyR}, and \pkg{SamplingStrata} about 2.7 times.  The ranking is
stable over the two years.  Between the first and the second year the
downloads of \pkg{stratification} and \pkg{SamplingStrata} decreased by
10\% and 25\% respectively, whereas those of \pkg{stratifyR} and
\pkg{stratbr} increased by 28\% and 13\%.  The same
ranking holds over a longer horizon: from 2018-01-01 to 2026-11-05 the
downloads were 114\,423 for \pkg{stratification}, 61\,374 for
\pkg{SamplingStrata}, 30\,050 for \pkg{stratifyR} and 27\,122 for
\pkg{stratbr}.

These figures must be interpreted with caution.  They refer to a single
mirror, include downloads by automated systems (continuous integration,
mirrors, crawlers) and installations triggered by reverse
dependencies---for instance, installing \pkg{stratbr} also installs
\pkg{stratification}---and do not measure actual use.  The differences
between the two most popular packages and the others are, however, large and
persistent: in the period observed, \pkg{stratification} and
\pkg{SamplingStrata} were by far the most downloaded packages for optimal
stratification from the Posit mirror.  The two less downloaded packages are
nevertheless included in the empirical comparison, which concerns all four
packages currently available.

%% ============================================================================
\section{Empirical comparison of the packages}
\label{sec:comparison}
%% ============================================================================

The four packages currently available on CRAN are compared on a simulated
population, in which the target variables of the survey are
known for all the units and are also the variables available for
stratification, so that all the methods have access to the \emph{same
information}.  Section~\ref{sec:population} describes the population,
Section~\ref{sec:design} the scenarios, the settings of the methods and the
common criterion used to evaluate all the partitions, and
Section~\ref{sec:implementation} the main steps of the code.  The results
are presented in Section~\ref{sec:results}, their variability between runs
in Section~\ref{sec:replications}, and the limitations of the comparison in
Section~\ref{sec:limitations}.

%% ----------------------------------------------------------------------------
\subsection{Simulated population}
\label{sec:population}
%% ----------------------------------------------------------------------------

A population of $N = 10\,000$ units (e.g., enterprises) is generated from a
highly skewed integer variable $Y_4$ (rounded log-normal, e.g., number of
employees) and three further variables: $Y_1$, strongly correlated with
$Y_4$ (e.g., value added); $Y_2$, moderately correlated with $Y_4$ and with
about one third of zeros (e.g., exports); and $Y_3$, almost
uncorrelated with the others (e.g., sustainability or ESG expenditure).
$Y_1$ and $Y_2$ are proportional to $Y_4$ times a mean-one log-normal error
$\exp(\sigma Z - \sigma^2/2)$, plus a small additive Gaussian error,
truncated from below; $Y_3$ is the sum of an independent log-normal component
and a component proportional to $Y_4$.  The names are only illustrative:
the variables are simulated, and their distributions reproduce the features
that matter for stratification (skewness, zeros, strength of the
association with size) rather than those of actual business data.

\begin{CodeChunk}
\begin{CodeInput}
R> library("stratification")
R> library("SamplingStrata")
R> N <- 10000
R> set.seed(1234)
R> Y4 <- round(rlnorm(N, meanlog = 3, sdlog = 1.2)) + 1
R> sigma_Y1 <- 0.40; sigma_Y2 <- 1.27; beta_Y3 <- 2
R> Y1 <- pmax(10, Y4 * 1500 * exp(sigma_Y1 * rnorm(N) - sigma_Y1^2 / 2) +
+               rnorm(N, 0, 500))
R> Y2 <- pmax(0, Y4 * 100 * exp(sigma_Y2 * rnorm(N) - sigma_Y2^2 / 2) +
+               rnorm(N, 0, 5000))
R> Y3 <- pmax(0, rlnorm(N, meanlog = 5, sdlog = 1.5) + beta_Y3 * Y4 +
+               rnorm(N, 0, 100))
R> frame_data <- data.frame(ID = 1:N, Y1 = Y1, Y2 = Y2, Y3 = Y3, Y4 = Y4)
\end{CodeInput}
\end{CodeChunk}

\begin{figure}[h!]
\centering
\includegraphics[width=0.55\textwidth]{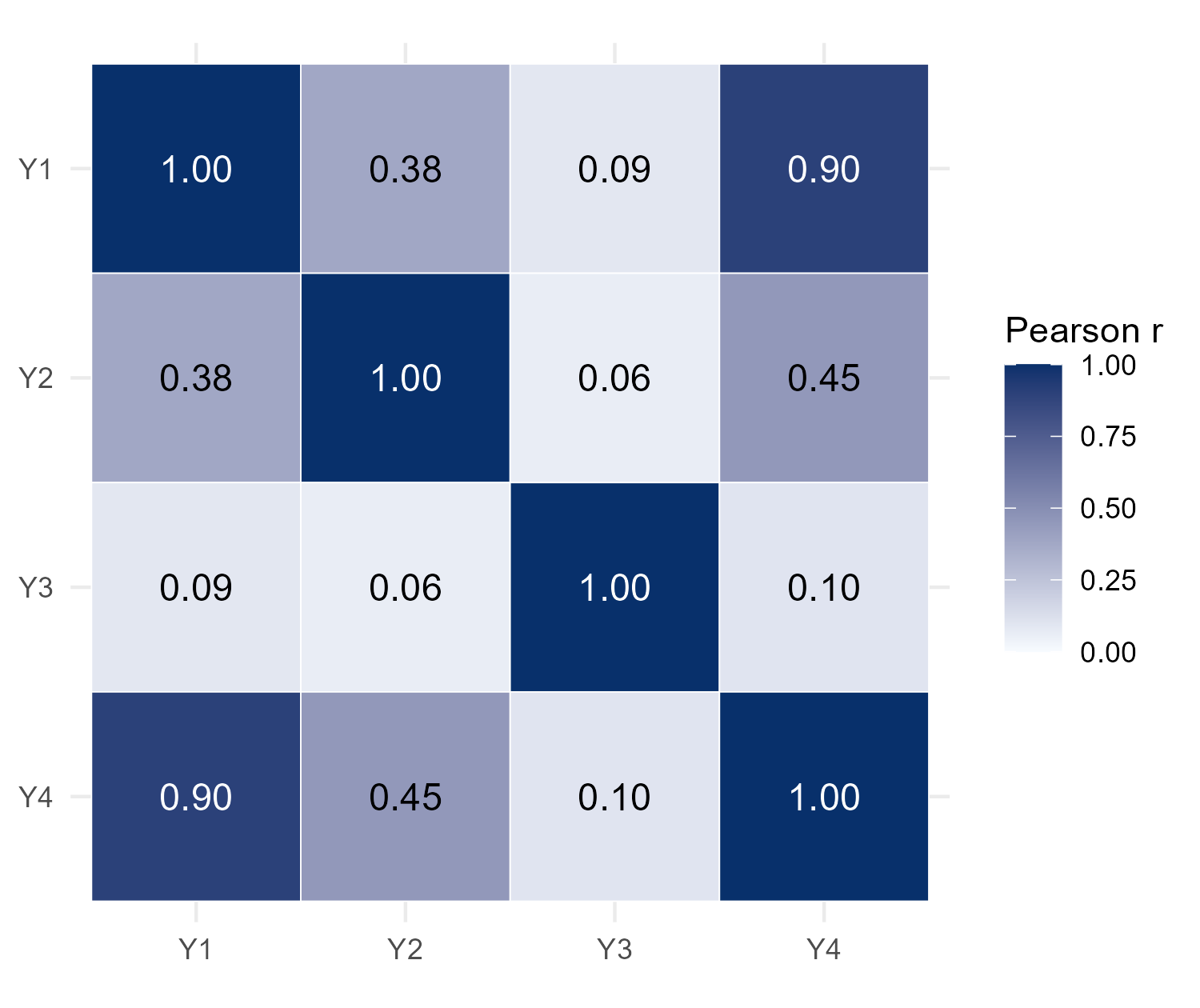}
\caption{Pearson correlation matrix of the four variables of the simulated
  population.}
\label{fig:cormatrix}
\end{figure}

$Y_4$ is strongly right-skewed (median 21, mean 41.9, maximum 1544), and
35\% of the units have $Y_2 = 0$.  The correlation structure is shown in
Figure~\ref{fig:cormatrix}: $Y_1$ and $Y_4$ are strongly correlated (0.90),
$Y_2$ is moderately correlated with both (0.38 and 0.45), and $Y_3$ is almost
uncorrelated with all the others (0.06--0.10).  The Spearman correlations of
$Y_1$, $Y_2$ and $Y_3$ with $Y_4$ are 0.93, 0.30 and 0.26; Pearson and
Spearman coefficients measure different forms of association, and both
indicate that $Y_2$ and $Y_3$ are only weakly related to the size variable.

\begin{figure}[t!]
\centering
\includegraphics[width=0.8\textwidth]{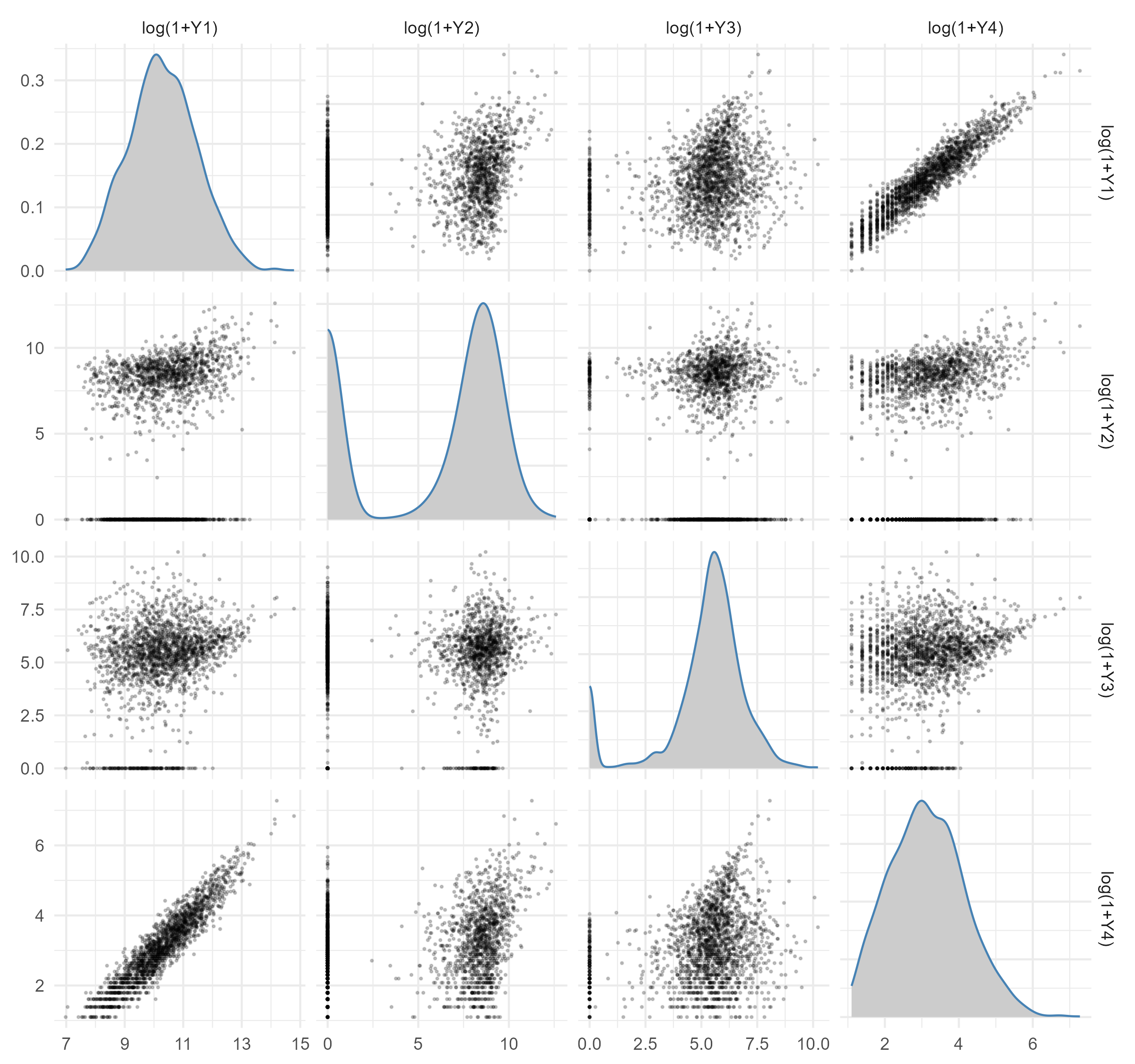}
\caption{Scatter plot matrix of the four variables of the simulated
  population on the logarithmic scale, $\log(1+Y_j)$.  The diagonal panels
  show the kernel density estimates of the marginal distributions.}
\label{fig:scatterlog}
\end{figure}

On the original scale all the distributions are extremely right-skewed,
with long tails and a few very large units, which is the typical situation
in which take-all strata matter.  Since on that scale the scatter plots are
compressed near the origin, Figure~\ref{fig:scatterlog} shows the joint
distributions on the logarithmic scale: the linear relation between $Y_1$
and $Y_4$ is evident, the mass of zeros of $Y_2$ appears as a separate
mode, $Y_3$ also has a small mass of zeros, and the clouds involving $Y_2$
and $Y_3$ show only a weak association with $Y_4$.

%% ----------------------------------------------------------------------------
\subsection{Design of the comparison}
\label{sec:design}
%% ----------------------------------------------------------------------------

In the simulated population, the four variables $Y_1$, $Y_2$, $Y_3$ and
$Y_4$ are known for all the units and are at the same time the target
variables of the survey and the variables available for stratification.  Each
method uses this information as far as it can: \pkg{SamplingStrata} stratifies simultaneously
on all the target variables of a scenario, whereas the three univariate
packages can stratify on one variable at a time.  The comparison is
therefore between the packages as they are available to a user, each with
its own capabilities, and not between optimisation algorithms with the same
search space; the two aspects are distinguished in the discussion of the
results (Section~\ref{sec:results}).

Full information on the target variables is assumed in order to compare
all four packages under the same conditions.  In practice, the values
available in the frame (from a census, from administrative registers or
from a previous survey, or predicted by a model) are only proxies of the
survey variables, and their relation with the targets has to be assessed
and taken into account by anticipating the variance of the targets in the
strata (Section~\ref{sec:features}); since only \pkg{stratification} and
\pkg{SamplingStrata} offer this possibility, a comparison under anticipated
variance would exclude two of the four packages.  The results should
therefore be read as a measure of how well each package exploits full
information on the target variables, that is, of the efficiency of the
design under ideal conditions; the implications of this assumption are
discussed in Section~\ref{sec:limitations}.

\paragraph{Scenarios.}  The performance of the methods may depend on the
number of target variables and on their correlation with each other.  Four
scenarios are considered, obtained by dropping the targets in increasing
order of their correlation with the other variables:
\begin{enumerate}
\item $Y_1$, $Y_2$, $Y_3$, $Y_4$, where $Y_3$ is almost uncorrelated with the
  other variables;
\item $Y_1$, $Y_2$, $Y_4$;
\item $Y_1$, $Y_4$;
\item $Y_4$ only (the univariate case).
\end{enumerate}
The mean absolute correlations of $Y_3$, $Y_2$, $Y_1$ and $Y_4$ with the
other three variables are 0.08, 0.30, 0.46 and 0.48.  The scenarios are nested, so that each
step isolates the effect of one target, and the size variable $Y_4$ is
always a target.  The sequence is not an exhaustive exploration of the
combinations of targets: in particular, the two targets of scenario~3 are
strongly correlated (0.90), which makes it the most favourable case for the
univariate methods; with two weakly correlated targets (e.g., $Y_3$ and
$Y_4$) the advantage of multivariate stratification can be expected to be
larger.
The precision constraint is an expected design CV of 5\% on the estimator of
the mean of each target in scenarios~1--3, and of 1\% in scenario~4.  The
stricter constraint in the univariate scenario is needed because, when the
only target is also the stratification variable, the within-stratum variance
becomes very small: with a CV of 5\% (and also of 2.5\%), the univariate
methods would satisfy the constraint with the minimum of two units per
stratum ($n = 2H$, with CVs well below the target), and the result would be
determined by the minimum stratum size rather than by the stratification
algorithm.  With a CV of 1\% the total sample size is always well above
$2H$ on the grid of $H$ used, although some individual strata may still be
allocated the minimum of two units.  Methods are always compared within a scenario.  Each
scenario is run with $H = 10$, 15 and 20 strata, imposed on all the methods,
so that the conclusions do not depend on a particular number of strata.

\paragraph{Methods.}  The four methods and their settings are:
\begin{itemize}
\item \pkg{SamplingStrata}: genetic algorithm (GA) of
  \code{optimStrata(method = "continuous")}, with the target variables of the
  scenario as stratification variables, 150 generations, a population of
  20 solutions, a mutation chance of 0.2 (\code{mut\_chance}) and a
  mutation factor of 0.05 (\code{mut\_factor}, the default value in
  version~1.6).  The mutation factor sets the amplitude of the mutation of
  the cut points: in version~1.5 it was fixed to 0.5, a value that in
  preliminary runs prevented the fine adjustment of the boundaries,
  especially with a single stratification variable.  Suggested solutions are part of the standard use of the
  package: the GA is initialised with two of them, built by \code{prepareSuggestion()}
  (Section~\ref{sec:samplingstrata}): cut points obtained by
  a one-dimensional $k$-means applied separately to each stratification
  variable, and a univariate solution obtained with the cumulative root
  frequency rule on the variable with the highest mean absolute correlation
  with the targets of the scenario.
\item \pkg{stratification}: Kozak algorithm, \code{strata.LH(algo = "Kozak")},
  with the target CV of the scenario, 20 repetitions and a safety cap of
  100\,000 iterations.
\item \pkg{stratifyR}: \code{strata.data(method = "cobyla")}, which minimises
  the Neyman objective $\sum_h W_h S_h$.  The default dynamic programming
  solver proved too slow for a population of this size in preliminary runs.
  The function requires a total sample size, set to $n = 1000$; with COBYLA
  and without finite population correction this value does not affect the
  objective function.
\item \pkg{stratbr}: \code{stratbr()}, with a population of 50 random-key
  vectors, 100 generations and 2 cores.  This method minimises the CV for a
  given sample size $n$, which must therefore be supplied even though our
  problem is the reverse one, and the boundaries depend on it.  The method
  was first run with a nominal $n = 1000$.  Since this value is much larger
  than the final sample sizes of scenarios~3 and~4, it was then run again,
  on its best target variable, with the nominal $n$ set to the smallest
  sample size obtained by the univariate methods in the same scenario and
  with the same $H$ (at least $2H$); for \pkg{stratbr} we report the better
  of the two runs.  This second run uses information from the other
  methods, which a user would not have: in practice, a consistent nominal
  size would be found by trial, running \pkg{stratbr} with a first guess of
  $n$, computing the sample size needed to satisfy the precision
  constraints with the resulting boundaries, running it again with that
  value, and repeating until $n$ no longer changes.  Our single adjustment
  is a sensitivity analysis rather than an implementation of this procedure,
  whose convergence we did not verify; like the ex post choice of the
  stratification variable, it is favourable to the method.
\end{itemize}
The settings of each method were chosen after preliminary runs, as those
giving the best results within a reasonable computing time; they do not
correspond to equal computing budgets.

In every scenario, each univariate method is run on each target variable of
the scenario (for instance, $Y_1$ and $Y_4$ in scenario~3), and each
resulting partition is evaluated with respect to all the targets.  We
report, as main result, the most favourable target (``best target''), chosen
ex post on the final sample size: this is favourable to the univariate
methods, since in practice the best variable is not known in advance.  For reference, we also report
the result obtained on the variable selected by a simple rule, the variable
with the highest mean absolute correlation with the other three; this rule is
applied once on the whole population and selects $Y_4$, which is a target in
all the scenarios.

\paragraph{Common evaluation.}  The univariate packages return boundaries and
an allocation that are optimal for the stratification variable only.  Only
the boundaries returned by each univariate package are used; the allocation
and the sample size are then determined by the common evaluation described
below.  In particular, the nominal sample size passed to \pkg{stratifyR} and
\pkg{stratbr} enters only their search for the boundaries, not the sample
sizes reported.  To compare the partitions on equal terms, every partition (of the GA, of the
suggested solutions and of the univariate methods) is evaluated in the same way: 
\begin{itemize}
\item stratum standard deviations of the targets with divisor $N_h - 1$, as in
Equation~\ref{eq:var} (the standard deviations computed by
\code{buildStrataDF()} with divisor $N_h$ are rescaled by
$\sqrt{N_h/(N_h-1)}$); 
\item multivariate Bethel allocation (\code{bethel()}) with
at least two units per stratum (all the units if $N_h < 2$); 
\item integer allocation obtained by rounding each $n_h$ up, with $n_h \le N_h$; 
\item expected design CVs recomputed with Equation~\ref{eq:var} on the integer allocation
(the denominator is the absolute value of the mean, positive here since all
the variables are non-negative).  
\end{itemize}

All the sample sizes reported below are totals of integer
allocations, and all the designs satisfy all the constraints.  Since the
allocation method is the same for all the partitions, differences in sample
size depend only on the stratum boundaries.

Two remarks on this criterion.  First, no package optimises exactly the
common criterion: the univariate packages optimise their own objectives
(Section~\ref{sec:packages}), and the GA evaluates its candidate solutions
with the Bethel allocation and the divisor $N_h$.  For the GA the
discrepancy is negligible: in all the runs, the continuous sample size
computed internally by \code{optimStrata()} and the continuous Bethel sample
size under the common evaluation differ by at most 1.1 units in the main run
and 1.6 in the replications of Section~\ref{sec:replications}.  Second,
rounding up gives a feasible integer allocation, not necessarily the
minimum integer one: the continuous total is a lower bound and the rounded
total an upper bound of the integer optimum.  In the results of the main
run reported below the two differ by less than 12 units (12.4 at most in the
replications), and the ranking between the GA and the best univariate method
is the same with both, except in scenario~4 with $H = 10$, where the two
continuous totals are practically equal (203.6).

%% ----------------------------------------------------------------------------
\subsection{Implementation}
\label{sec:implementation}
%% ----------------------------------------------------------------------------

The main steps are shown below for one scenario (scenario 2) and one value of $H$; the
complete script, which loops over scenarios and values of $H$ and saves all
the results, is part of the replication materials.  The precision
constraints are a data frame with one CV per target.

\begin{CodeChunk}
\begin{CodeInput}
R> targets <- c("Y1", "Y2", "Y4")
R> H <- 15
R> target_cv <- 0.05
R> k <- length(targets)
R> errors <- data.frame(DOM = "DOM1", t(rep(target_cv, k)), domainvalue = 1)
R> names(errors)[2:(k + 1)] <- paste0("CV", 1:k)
\end{CodeInput}
\end{CodeChunk}

For \pkg{SamplingStrata}, the frame contains the target variables both as
stratification variables (\code{X1}, \ldots) and as target variables
(\code{Y1}, \ldots).  The suggested solutions are built by
\code{prepareSuggestion()} and passed to \code{optimStrata()}.  The example
uses the function \code{prepareSuggestion()} and the argument
\code{mut\_factor} of \code{optimStrata()}, both introduced in
\pkg{SamplingStrata}~1.6.

\begin{CodeChunk}
\begin{CodeInput}
R> tf <- frame_data[, targets]
R> frame_ss <- data.frame(ID = frame_data$ID,
+    setNames(tf, paste0("X", 1:k)), setNames(tf, paste0("Y", 1:k)),
+    domainvalue = 1)
R> set.seed(1234)
R> sugg <- prepareSuggestion(frame_ss, nStrata = H)
R> set.seed(1234)
R> sol <- optimStrata(method = "continuous", framesamp = frame_ss,
+    errors = errors, nStrata = H, suggestions = sugg,
+    iter = 150, pops = 20, mut_chance = 0.2, mut_factor = 0.05,
+    writeFiles = FALSE, showPlot = FALSE)
R> ga_strata <- sol$framenew$LABEL[match(frame_data$ID, sol$framenew$ID)]
\end{CodeInput}
\end{CodeChunk}

The univariate methods are run on each variable \code{v} (here $Y_2$), and
their boundaries are converted into stratum labels.

\begin{CodeChunk}
\begin{CodeInput}
R> v <- "Y2"
R> x <- frame_data[[v]]
R> set.seed(1234)
R> b_kozak <- strata.LH(x = x, CV = target_cv, Ls = H, algo = "Kozak",
+    algo.control = list(maxiter = 100000, rep = 20))$bh
R> b_stratifyR <- stratifyR::strata.data(data = x, h = H, n = 1000,
+    method = "cobyla")$OSB[-H]
R> b_stratbr <- stratbr::stratbr(X = x, H = H, n = 1000, tampop = 50,
+    totgen = 100, cores = 2)$bk
R> to_strata <- function(x, b)
+    findInterval(x, sort(unique(b)), left.open = TRUE) + 1
R> kozak_strata <- to_strata(x, b_kozak)
R> stratifyR_strata <- to_strata(x, b_stratifyR)
R> stratbr_strata <- to_strata(x, b_stratbr)
\end{CodeInput}
\end{CodeChunk}

A unit whose value equals a boundary is assigned to the lower stratum,
$(b_{h-1}, b_h]$, as \pkg{stratifyR} and \pkg{stratbr} do; the Kozak
boundaries returned by \pkg{stratification} are midpoints between
consecutive distinct values of the variable, so that no unit coincides with
them and the convention is immaterial.  Every partition is then evaluated by
the same function, which implements the common evaluation described in
Section~\ref{sec:design}.

\begin{CodeChunk}
\begin{CodeInput}
R> evaluate_partition <- function(strata, targets, errors) {
+    k <- length(targets)
+    fk <- data.frame(X1 = as.integer(factor(strata)),
+      setNames(frame_data[, targets, drop = FALSE], paste0("Y", 1:k)),
+      domainvalue = 1)
+    s <- buildStrataDF(fk, progress = FALSE, verbose = FALSE)
+    S <- paste0("S", 1:k); M <- paste0("M", 1:k)
+    s[S] <- lapply(s[S], function(z) z * ifelse(s$N > 1,
+      sqrt(s$N / (s$N - 1)), 1))
+    nh <- bethel(s, errors, minnumstrat = 2, realAllocation = TRUE)
+    nh <- pmin(s$N, pmax(pmin(2, s$N), ceiling(as.numeric(nh) - 1e-9)))
+    W <- s$N / sum(s$N)
+    cv <- sapply(1:k, function(j) sqrt(sum(W^2 * (1 / nh - 1 / s$N) *
+      s[[S[j]]]^2)) / abs(sum(W * s[[M[j]]])))
+    list(n = sum(nh), strata = nrow(s), cv = cv)
+  }
R> partitions <- list(GA = ga_strata, Kozak = kozak_strata,
+    stratifyR = stratifyR_strata, stratbr = stratbr_strata)
R> sapply(partitions, function(s) evaluate_partition(s, targets, errors)$n)
\end{CodeInput}
\begin{CodeOutput}
       GA     Kozak stratifyR   stratbr 
      112       682       685       702 
\end{CodeOutput}
\end{CodeChunk}

In this example the GA requires 112 units, against 682, 685 and 702 units
for the Kozak algorithm, \pkg{stratifyR} and \pkg{stratbr} stratifying on
$Y_2$; these are the values of scenario~2 with $H = 15$ in
Tables~\ref{tab:summary} and~\ref{tab:results}, except for \pkg{stratbr},
for which the tables report the better run with the nominal sample size set
to the final one (687 units), and whose result may differ slightly between
executions (Section~\ref{sec:replications}).

%% ----------------------------------------------------------------------------
\subsection{Results}
\label{sec:results}
%% ----------------------------------------------------------------------------

\begin{figure}[t!]
\centering
\includegraphics[width=\textwidth]{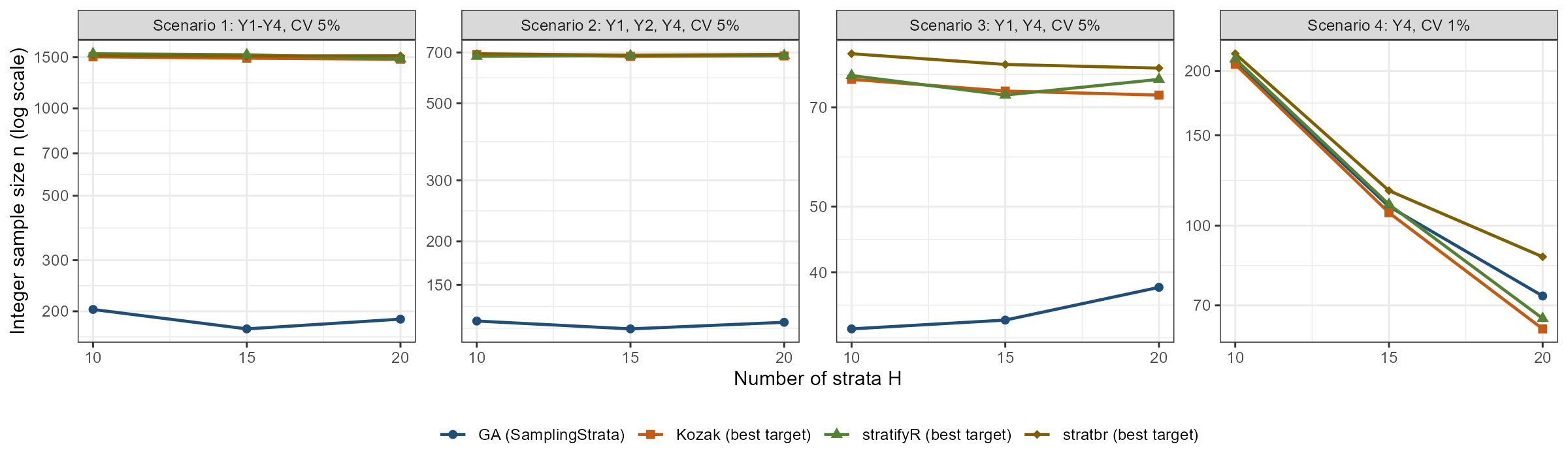}
\caption{Integer sample size as a function of the number of strata $H$ in
  the four scenarios: GA of \pkg{SamplingStrata} and univariate methods
  (most favourable target variable of the scenario; for \pkg{stratbr}, better
  of the two nominal sample sizes, see Table~\ref{tab:results}).  Logarithmic
  vertical scale, with a different range in each panel.}
\label{fig:results}
\end{figure}

\begin{figure}[t!]
\centering
\includegraphics[width=0.85\textwidth]{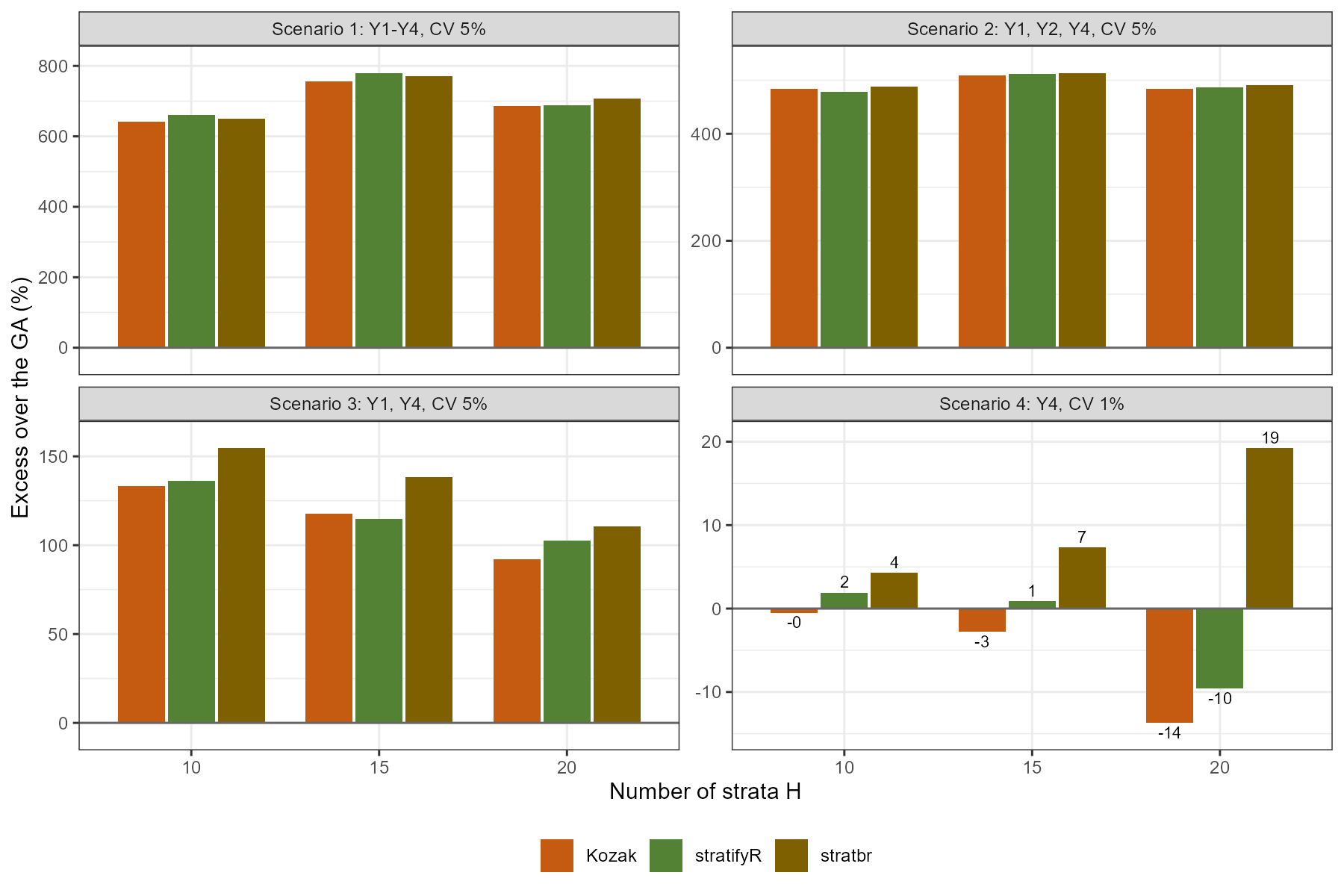}
\caption{Excess sample size of each univariate method (most favourable target
  variable of the scenario; for \pkg{stratbr}, better of the two nominal
  sample sizes) over the GA of \pkg{SamplingStrata}, in
  percent of the GA sample size, by scenario and number of strata $H$.
  Negative values: the univariate method requires fewer units than the GA.
  The vertical scale differs between panels.}
\label{fig:excess}
\end{figure}

Table~\ref{tab:summary} summarises the results: for each scenario and value
of $H$ it compares the smallest sample size obtained by the univariate
methods with the sample size of the GA of \pkg{SamplingStrata}.
Table~\ref{tab:results} gives the detail for each univariate method,
Figure~\ref{fig:results} displays the sample sizes as a function of $H$, on
a logarithmic scale (equal vertical distances correspond to equal ratios,
not to equal differences), and Figure~\ref{fig:excess} shows the excess
sample size of each univariate method over the GA.  All the designs satisfy
the precision constraints: the largest expected CV of each design is between
4.30\% and 4.99\% in scenarios~1--3 and between 0.93\% and 0.99\% in
scenario~4.  The univariate methods always produce $H$ non-empty strata;
in the main run the GA produces $H$ strata except in scenario~3 with
$H = 20$ (19 strata), and in the replications of
Section~\ref{sec:replications} 24 of the 240 runs of the GA use fewer than
$H$ strata, at most three fewer.

\begin{table}[t!]
\centering
\begin{tabular}{@{}lrrrr@{}}
\toprule
Scenario (target CV) & $H$ & Best univariate & GA & Univariate / GA \\
\midrule
1: $Y_1, Y_2, Y_3, Y_4$ (5\%) & 10 & 1505 & \textbf{203} & 7.4 \\
                              & 15 & 1488 & \textbf{174} & 8.6 \\
                              & 20 & 1476 & \textbf{188} & 7.9 \\
\midrule
2: $Y_1, Y_2, Y_4$ (5\%)      & 10 &  682 & \textbf{118} & 5.8 \\
                              & 15 &  682 & \textbf{112} & 6.1 \\
                              & 20 &  684 & \textbf{117} & 5.8 \\
\midrule
3: $Y_1, Y_4$ (5\%)           & 10 &   77 & \textbf{33} & 2.3 \\
                              & 15 &   73 & \textbf{34} & 2.1 \\
                              & 20 &   73 & \textbf{38} & 1.9 \\
\midrule
4: $Y_4$ (1\%)                & 10 & \textbf{206} & 207 & 1.00 \\
                              & 15 & \textbf{106} & 109 & 0.97 \\
                              & 20 &  \textbf{63} &  73 & 0.86 \\
\bottomrule
\end{tabular}
\caption{Summary of the results: integer sample size of the best univariate
  method (smallest among Kozak, \pkg{stratifyR} and \pkg{stratbr}, each on
  the most favourable target variable of the scenario) and of the GA of
  \pkg{SamplingStrata}.  In bold the smallest sample size.  Last column:
  best univariate sample size divided by the sample size of the GA.  Target
  CV: 5\% in scenarios~1--3, 1\% in scenario~4; sample sizes are comparable
  only within a scenario.}
\label{tab:summary}
\end{table}

\begin{table}[t!]
\centering
\small
\begin{tabular}{@{}lrrrrrr@{}}
\toprule
Scenario & $H$ & Kozak & \pkg{stratifyR} & \pkg{stratbr} & GA & Ratio \\
\midrule
1: $Y_1, Y_2, Y_3, Y_4$ & 10 & 1505 ($Y_2$) & 1542 ($Y_2$) & 1522 ($Y_2$) & 203 & 7.4 \\
                        & 15 & 1488 ($Y_2$) & 1530 ($Y_2$) & 1515 ($Y_2$)$^*$ & 174 & 8.6 \\
                        & 20 & 1476 ($Y_2$) & 1480 ($Y_2$) & 1517 ($Y_2$)$^*$ & 188 & 7.9 \\
\midrule
2: $Y_1, Y_2, Y_4$      & 10 &  690 ($Y_2$) &  682 ($Y_2$) &  694 ($Y_2$)$^*$ & 118 & 5.8 \\
                        & 15 &  682 ($Y_2$) &  685 ($Y_2$) &  687 ($Y_2$)$^*$ & 112 & 6.1 \\
                        & 20 &  684 ($Y_2$) &  686 ($Y_2$) &  691 ($Y_2$)$^*$ & 117 & 5.8 \\
\midrule
3: $Y_1, Y_4$           & 10 &   77 ($Y_1$) &   78 ($Y_1$) &   84 ($Y_4$)$^*$ &  33 & 2.3 \\
                        & 15 &   74 ($Y_1$) &   73 ($Y_1$) &   81 ($Y_1$)$^*$ &  34 & 2.1 \\
                        & 20 &   73 ($Y_1$) &   77 ($Y_1$) &   80 ($Y_4$)$^*$ &  38 & 1.9 \\
\midrule
4: $Y_4$ (CV 1\%)       & 10 &  206 ($Y_4$) &  211 ($Y_4$) &  216 ($Y_4$)$^*$ & 207 & 1.00 \\
                        & 15 &  106 ($Y_4$) &  110 ($Y_4$) &  117 ($Y_4$)$^*$ & 109 & 0.97 \\
                        & 20 &   63 ($Y_4$) &   66 ($Y_4$) &   87 ($Y_4$)$^*$ &  73 & 0.86 \\
\bottomrule
\end{tabular}
\caption{Detail of the results: integer sample size needed to satisfy the
  precision constraints (5\% in scenarios~1--3, 1\% in scenario~4), common
  evaluation.  Univariate methods: most favourable target variable of the
  scenario (variable in parentheses).  GA:
  \pkg{SamplingStrata}, stratifying on the targets of the scenario.
  \pkg{stratbr}: better of the runs with nominal $n = 1000$ and with nominal
  $n$ equal to the smallest sample size obtained by the univariate methods
  with $n = 1000$ in the same scenario and with the same $H$ ($^*$: the
  latter).  Last column: best
  univariate sample size divided by the GA sample size.}
\label{tab:results}
\end{table}

\paragraph{Several target variables.}  In scenarios~1--3 the GA of
\pkg{SamplingStrata} gives the smallest sample in all the cases examined.
The best univariate method requires about twice as many units with two
targets (ratio 1.9--2.3), between 5.8 and 6.1 times as many with three
targets, and between 7.4 and 8.6 times as many with four targets.  The
advantage of the multivariate method thus increases with the number of
targets and with their diversity: a univariate partition can be efficient
for one variable, but not for several variables related to each other in
different ways.  The contribution of the almost uncorrelated variable $Y_3$
is visible in the step from scenario~2 to scenario~1: adding $Y_3$
increases the GA sample size by 60 to 85 units, and the best univariate
sample size by about 800 units.  When information on a weakly correlated
target is available, only a method that stratifies on several variables
simultaneously can exploit it.

Most of this advantage derives from the possibility of stratifying on
several variables, which among the packages examined only
\pkg{SamplingStrata} offers, rather than from the search algorithm.  A
simple multivariate partition, not optimised, already does better than the
best univariate method: the suggested solution obtained by one-dimensional
$k$-means on each target, combined with the rule of
Section~\ref{sec:samplingstrata}, requires 356, 311 and 374 units in
scenario~1, 237, 203 and 251 in scenario~2, and 46, 58 and 64 in
scenario~3 (for $H = 10$, 15 and 20).  The optimisation of the GA reduces
these sample sizes by a further 28--53\% (in percent of the $k$-means
solution); since the GA is initialised with this partition and with a
univariate one, the reduction also includes any advantage of the second
suggested solution.

The GA is a heuristic and does not always reach the optimum: in scenarios
1--3 the sample size obtained with $H = 20$ is larger than that obtained with
$H = 15$ (188 vs.\ 174, 117 vs.\ 112, 38 vs.\ 34), although a solution with
fewer strata is also admissible with $H = 20$.  The replications of
Section~\ref{sec:replications} show that this depends partly on the random
seed: on average over 20 runs, $H = 20$ gives a larger sample size than
$H = 15$ in scenarios~1 and~3, and about the same in scenario~2.  These differences are small compared with the gap with the
univariate methods.

\paragraph{A single target variable.}  In scenario~4 all the methods
stratify on the same variable, so that the comparison is between search
algorithms with the same search space.  With $H = 10$ and $H = 15$ the GA and
the dedicated univariate algorithms give similar sample sizes: the Kozak
algorithm requires 0.5\% and 2.8\% fewer units than the GA, and
\pkg{stratifyR} 1.9\% and 0.9\% more (in percent of the GA sample size).
With $H = 20$ the univariate algorithms are more efficient: the Kozak
algorithm requires 13.7\% fewer units than the GA and \pkg{stratifyR}
9.6\% fewer.  The GA improves substantially on its univariate suggested
solution (from 229, 122 and 94 to 207, 109 and 73 units); with the same
seed and the mutation factor fixed to 0.5, as in version~1.5, it obtained
223, 117 and 78 units.  The Kozak algorithm, which explores the boundaries of a single
variable directly, still gives the best results, and its advantage grows
with the number of strata, that is, with the size of the search space.
For univariate problems, \pkg{stratification} remains preferable.

\paragraph{Univariate methods.}  The Kozak algorithm and \pkg{stratifyR} give
very similar results in all the scenarios (differences within 6\% in
scenarios 1--3 and within 5\% in scenario 4, in both directions).
The results of \pkg{stratbr} depend strongly on the nominal sample size.
With $n = 1000$ it was close to the other two methods with three and four
targets, but clearly less efficient when the samples are small: 105, 96 and
102 units in scenario~3, and 367, 318 and 213 units in scenario~4.  With the
nominal $n$ set to the final sample size, these values fall to 84, 81 and
80 units, and to 216, 117 and 87 units, while in scenarios~1 and~2 they
change by less than 3\% (these are the values reported in
Table~\ref{tab:results} and in the figures, in all but one case).  Even so,
\pkg{stratbr} remains less efficient than the Kozak algorithm: 1--3\%
larger samples in scenarios~1 and~2, 9--10\% in scenario~3 and 5--38\% in
scenario~4.  The
variable on which the univariate methods perform best is $Y_2$ with three
and four targets---the most heterogeneous target, with many zeros---and
$Y_1$ with two targets (except \pkg{stratbr} with $H = 10$ and $H = 20$, best on $Y_4$).  Stratifying on the variable selected by the
correlation rule ($Y_4$) gives larger samples: with the Kozak algorithm
1546--1556 units in scenario~1, 821--858 in scenario~2 and 82--84 in
scenario~3.

\paragraph{Computing time.}  On a Windows~10 PC, one run of the GA took
2.2--4.9 minutes; one set of boundaries took 0.5--5.4 minutes with the Kozak
algorithm, 7--38 seconds with \pkg{stratifyR} and 2.4--9.6 minutes with
\pkg{stratbr} with $n = 1000$ (0.3--18.3 minutes in the additional runs with
the nominal sample size set to the final one).  The Bethel allocation and the evaluation of a partition take
a fraction of a second.  These times are acceptable for a design task of
this size performed once; with several domains, a larger number of strata
or a systematic tuning of the parameters they can become relevant.

%% ----------------------------------------------------------------------------
\subsection{Variability between runs}
\label{sec:replications}
%% ----------------------------------------------------------------------------

The results above refer to one run of each method.  To assess how much they
depend on the random seed, the two stochastic methods whose comparison
determines the conclusions, the GA of \pkg{SamplingStrata} and the Kozak
algorithm of \pkg{stratification}, were run 20 more times for every scenario
and value of $H$, with seeds 1001--1020 and the same settings; the Kozak
algorithm was run on the best target variable of the main run.  The other
two packages were not replicated.  \pkg{stratifyR} is deterministic: its
COBYLA solver uses random restarts, but fixes their seeds internally, so
that its result does not change with the seed.  \pkg{stratbr} is stochastic and
not exactly reproducible (see Computational details), but the conclusions
do not depend on it: in scenarios~1--3 it requires two to nine times as
many units as the GA, as the other univariate methods; it is never the best
univariate method; and in scenario~4 it requires 5--38\% more units than
the Kozak algorithm.  In the runs available, its variability is small
compared with these differences: in four complete executions of the
script, 11 of the 12 sets of boundaries computed with $n = 1000$ were
always identical, and the twelfth ($Y_1$, $H = 10$) gave sample sizes
differing by 1--4\% (1640 and 1624 units in scenario~1, 974 and 986 in
scenario~2, 102 and 106 in scenario~3); of the runs with the nominal sample
size set to the final one, ten were always identical, one changed by
1.2\% (1559 and 1540 units), and one was run on a different variable,
because of the previous change (scenario~3 with $H = 10$: 81 units on
$Y_1$, 84 on $Y_4$).  The last three executions gave identical results for
all the runs of \pkg{stratbr}.  A consistent replication
would require, in each replication, both runs with the two nominal sample
sizes (about two hours per replication).

\begin{table}[t!]
\centering
\small
\setlength{\tabcolsep}{4pt}
\begin{tabular}{@{}lrrrrrrr@{}}
\toprule
 & & \multicolumn{2}{c}{GA} & \multicolumn{2}{c}{Kozak} &
 \multicolumn{2}{c}{Kozak / GA} \\
\cmidrule(lr){3-4}\cmidrule(lr){5-6}\cmidrule(lr){7-8}
Scenario & $H$ & Mean (SD) & Range & Mean (SD) & Range & Range & GA smaller \\
\midrule
1: $Y_1, Y_2, Y_3, Y_4$ & 10 & 217.8 (10.4) & 202--244 & 1505.9 (2.5) & 1503--1510 & 6.16--7.48 & 100\% \\
                        & 15 & 184.3 (8.1)  & 169--201 & 1495.0 (0.2) & 1495--1496 & 7.44--8.85 & 100\% \\
                        & 20 & 192.8 (15.8) & 167--237 & 1473.0 (2.8) & 1468--1478 & 6.19--8.85 & 100\% \\
\midrule
2: $Y_1, Y_2, Y_4$      & 10 & 130.3 (9.0)  & 112--145 &  689.1 (2.0) &  681--690  & 4.70--6.16 & 100\% \\
                        & 15 & 103.8 (11.2) &  88--122 &  681.1 (0.6) &  680--683  & 5.57--7.76 & 100\% \\
                        & 20 & 104.8 (22.8) &  83--176 &  681.7 (1.7) &  679--685  & 3.86--8.25 & 100\% \\
\midrule
3: $Y_1, Y_4$           & 10 &  35.3 (1.5)  &  33--39  &   77.8 (0.6) &   76--79   & 1.95--2.39 & 100\% \\
                        & 15 &  32.0 (1.8)  &  30--36  &   74.0 (0.5) &   73--75   & 2.03--2.50 & 100\% \\
                        & 20 &  39.0 (2.2)  &  36--44  &   74.0 (0.4) &   73--75   & 1.66--2.08 & 100\% \\
\midrule
4: $Y_4$ (CV 1\%)       & 10 & 207.2 (0.6)  & 207--209 &  206.3 (0.5) &  206--207  & 0.99--1.00 &   0.0\% \\
                        & 15 & 109.0 (1.6)  & 106--112 &  106.2 (0.6) &  105--107  & 0.94--1.01 &   1.5\% \\
                        & 20 &  72.4 (1.8)  &  68--76  &   65.7 (2.1) &   62--69   & 0.82--1.01 &   0.8\% \\
\bottomrule
\end{tabular}
\caption{Replications with 20 random seeds: mean (standard deviation) and
  range of the integer sample size of the GA of \pkg{SamplingStrata} and of
  the Kozak algorithm, and range of the ratio Kozak / GA over the 400 pairs
  formed by one run of each method; last column: percentage of these pairs
  in which the GA gives the smaller sample.}
\label{tab:replications}
\end{table}

\begin{figure}[t!]
\centering
\includegraphics[width=0.85\textwidth]{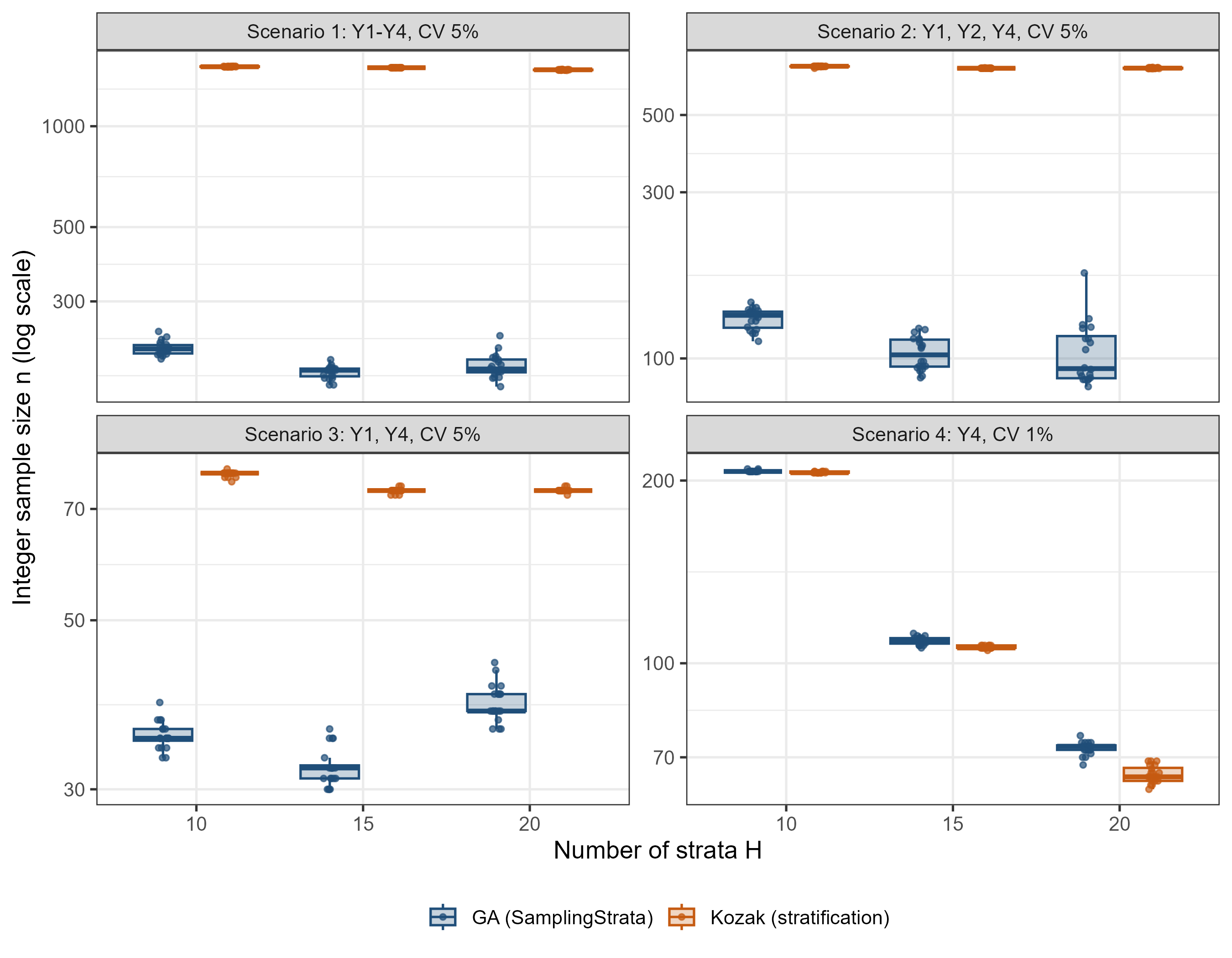}
\caption{Distribution of the integer sample size over 20 replications with
  different random seeds (one point per replication): GA of \pkg{SamplingStrata} and Kozak algorithm of
  \pkg{stratification} (best target variable of the main run), by scenario
  and number of strata $H$.  Logarithmic vertical scale, with a different
  range in each panel.}
\label{fig:replications}
\end{figure}

The results are summarised in Table~\ref{tab:replications} and
Figure~\ref{fig:replications}.  Since the seed does not link a run of the
GA to a run of the Kozak algorithm, the two distributions are compared by
pairing every run of the GA with every run of the Kozak algorithm (400 pairs
for each scenario and value of $H$).  The conclusions of
Section~\ref{sec:results} do not depend on the seed.  In scenarios~1--3
every run of the GA gives a smaller sample than every run of the Kozak
algorithm, with a ratio Kozak / GA between 3.9 and 8.9 with three and four
targets and between 1.7 and 2.5 with two targets.  In scenario~4 a run of
the GA gives a smaller sample than a run of the Kozak algorithm in 0\%,
1.5\% and 0.8\% of the pairs for $H = 10$, 15 and 20, and the same sample
size in 26\%, 9\% and 0.5\% of them; the best of the 20 runs of the Kozak
algorithm (206, 105 and 62 units) is better than the best run of the GA
(207, 106 and 68 units), and on average the GA requires 0.4\%, 2.6\% and
10.2\% more units.  The Kozak algorithm is very stable (coefficient of variation of the
sample size between 0.0\% and 3.2\%).  The GA is equally stable with a
single target (0.3\%--2.4\%), but varies more with several targets
(4.1\%--21.8\%), especially with $H = 20$, where the search space is
largest: in scenario~2 with $H = 20$ the sample size ranges from 83 to 176
units.  The fine mutation that improves the search with a single
stratification variable does not have the same effect with several
variables: compared with the replications computed with the mutation
factor fixed to 0.5, the mean sample size of the GA in scenarios~1--3
decreased in three cases out of nine and increased in the other six, and
its standard deviation increased in eight cases out of nine.  The results of the main run lie within the range of the
replications, except for the Kozak algorithm in scenario~1 with $H = 15$,
where the main run (1488) is slightly better than all the replications
(1495--1496).

%% ----------------------------------------------------------------------------
\subsection{Limitations}
\label{sec:limitations}
%% ----------------------------------------------------------------------------

The results refer to a single simulated population.  The variability due to
the random seed has been assessed for the GA and the Kozak algorithm
(Section~\ref{sec:replications}), but not for \pkg{stratbr}, for which a
single run (two, with the two nominal sample sizes) is reported; the
differences of a few units between the Kozak algorithm and \pkg{stratifyR}
are also of the order of the variability between runs of the Kozak
algorithm.  The
settings of the algorithms were chosen by the authors and do not correspond
to equal computing budgets; for \pkg{stratbr}, in particular, the results
depend on the nominal sample size, as shown above, and for the GA on the
mutation parameters, which we kept equal in all the scenarios although the
fine mutation is advantageous mainly with a single stratification
variable.  The comparison assumes
full information on the target variables, the same values that the survey
is meant to estimate: it measures the efficiency of the design under ideal
conditions.  When the targets must be anticipated from auxiliary variables,
from a register of a previous year or from model predictions, the
information is different; we conjecture that the gains of all the methods
would then be smaller, but quantifying them requires an experiment in which
the variables used for the design differ from the target variables.  Assessing the methods under anticipated variances, and
replicating the experiment over populations with different structures, is
left for future work.

%% ============================================================================
\section{Discussion and conclusions}
\label{sec:conclusions}
%% ============================================================================

Five \proglang{R} packages on CRAN have been devoted to the determination of
optimal stratum boundaries; one of them, \pkg{stratvns}, was archived in 2025
and is no longer available.  Three of the four available packages
(\pkg{stratification}, \pkg{stratifyR} and \pkg{stratbr}) solve the
univariate problem, with different algorithms (generalised
Lavall\'ee-Hidiroglou with Sethi or Kozak search, dynamic programming and
derivative-free solvers, biased random-key genetic algorithm) and different
formulations (minimum sample size for a given precision, or maximum
precision for a given sample size, with the number of strata fixed in
advance).  Only \pkg{SamplingStrata} addresses the multivariate and
multi-domain problem, optimising boundaries and Bethel-Chromy allocation
jointly.  Only \pkg{stratification} and \pkg{SamplingStrata} anticipate the
variance of the target variables through a model linking them to the
stratification variables, and only \pkg{SamplingStrata} accounts for spatial
autocorrelation.  In the last two years \pkg{stratification} and
\pkg{SamplingStrata} have been the most downloaded of these packages from
the Posit CRAN mirror.

The empirical comparison was designed so that all the methods have access to
the same information, and all the partitions were evaluated with the same
allocation method, integer allocations and the same definition of variance.
On a simulated population with four variables that are both targets and
stratification variables, and with the settings described in
Section~\ref{sec:design}, it leads to the following conclusions.
\begin{itemize}
\item With several target variables, stratifying simultaneously on all of
  them, as \pkg{SamplingStrata} does, gives much smaller samples than any
  univariate stratification, even when the univariate methods are allowed to
  choose ex post the most favourable target as stratification variable: in our example
  the best univariate sample is about two times larger with two targets and
  between 5.8 and 8.6 times larger with three and four targets.  In
  scenarios~1--3, which have the same precision constraint, the advantage
  increases with the number of targets and with their diversity, and is
  largest when some targets are weakly correlated with the others.  Each of
  20 runs of the GA with different random seeds gave a smaller sample than
  each of 20 runs of the Kozak algorithm.
\item This advantage derives mainly from the possibility of stratifying on
  several variables, which only \pkg{SamplingStrata} offers: a simple
  multivariate partition built by one-dimensional $k$-means already does
  better than the best univariate method, and the genetic algorithm,
  initialised with this partition and with a univariate one, reduces its
  sample size by a further 28--53\%.
\item With a single target variable, when all the methods search the same
  space, the genetic algorithm with the fine mutation of
  \pkg{SamplingStrata}~1.6 is close to the dedicated univariate algorithms
  with 10 and 15 strata (within 3\% of the Kozak algorithm, and better than
  \pkg{stratifyR}), whereas with 20 strata the Kozak algorithm of
  \pkg{stratification} required 14\% fewer units; over 20 runs of each
  method, a run of the genetic algorithm gave a smaller sample than a run of
  the Kozak algorithm in at most 1.5\% of the pairs, and the best run of the
  Kozak algorithm was better than the best run of the genetic algorithm.
\item Among the univariate packages, \pkg{stratification} (Kozak) and
  \pkg{stratifyR} perform similarly, \pkg{stratifyR} being the fastest;
  \pkg{stratbr} requires a nominal sample size, which must be set by trial
  close to the final one, and even so it was less efficient than the other
  two, particularly when the samples were small.
\end{itemize}

The choice of the package should therefore be driven by the structure of the
problem.  For a survey with essentially one target variable,
\pkg{stratification} and \pkg{stratifyR} are efficient and fast;
\pkg{stratification} also offers features specific to business surveys, such
as take-none strata and models for the discrepancy between the
stratification variable and the survey variable.  For multipurpose surveys,
in which precision constraints must be satisfied simultaneously for several
target variables, possibly in several domains and in the presence of spatial
autocorrelation, \pkg{SamplingStrata} is the only available tool, and the
gains it allows can be large.

The comparison also highlighted an aspect of \pkg{SamplingStrata} that
deserves attention: the genetic algorithm can stop at local optima, so that
it should be initialised with sensible suggested solutions, such as those
built by \code{prepareSuggestion()}, and its results should be checked for
different numbers of strata and, with several stratification variables,
for different random seeds.  The limitations of the comparison, in
particular the full-information setting and the single simulated
population, are discussed in Section~\ref{sec:limitations}.

%% ============================================================================
\section*{Computational details}
%% ============================================================================

The results in Section~\ref{sec:comparison} were obtained with \proglang{R}
4.6.0 \citep{R} on a Windows~10 (x86\_64) PC, using \pkg{stratification}
2.2-7, \pkg{SamplingStrata} 1.6, \pkg{stratifyR} 2.1-0 and \pkg{stratbr} 1.2
from CRAN; the versions of the packages and the output of
\code{sessionInfo()} are saved with the results in the replication
materials.
The complete computation (boundaries of the univariate methods on four
variables and three values of $H$, Kozak boundaries also with CV = 1\%, and
12 runs of the genetic algorithm) took about two hours and 20 minutes, most of
it for \pkg{stratbr} and the genetic algorithm; the additional runs of
\pkg{stratbr} with the nominal sample size set to the final one took about
50 minutes, and the 20 replications of Section~\ref{sec:replications} (240
runs of the genetic algorithm and 180 of the Kozak algorithm, whose
boundaries are shared by the scenarios with the same target variable and
target CV) took about 18 hours, for a total of about 21 hours.  The
replication material, provided as ancillary files of this preprint and
archived on Zenodo (\doi{10.5281/zenodo.24943250}), is a
single standalone script, \code{code.R}, with
three modes: \code{mode <- "saved"} (default) reads the saved results of
all the computations and rebuilds all the tables, figures and numbers of the
paper, executing the code shown in Sections~\ref{sec:population}
and~\ref{sec:implementation} (about 15 minutes); \code{mode <- "quick"}
recomputes everything with light settings of the algorithms (about 30
minutes, with results similar to those of the paper); \code{mode <- "full"}
recomputes everything with the settings of the paper.  The replications are
saved after each one, so that an interrupted computation is resumed from the
first missing replication.
Random number generators are initialised with fixed seeds.  Four complete
executions of the script gave identical results for the Kozak algorithm,
both in the main run and in the 20 replications, and for \pkg{stratifyR},
which is run only in the main run.  The last two executions, one with the
source package of \pkg{SamplingStrata}~1.6 submitted to CRAN and
\pkg{stratifyR}~2.0-4, the other with the versions listed above, gave
identical results for all the methods, including the genetic algorithm and
\pkg{stratbr}.  \pkg{stratbr}, however, runs on a parallel cluster and is
not exactly reproducible: in earlier executions a few of its results
changed by 1--4\% (Section~\ref{sec:replications}); the values reported are
those of the latest execution.
The download statistics in Section~\ref{sec:popularity} were retrieved on
2026-11-13 with \pkg{cranlogs} \citep{cranlogs}; the two daily series
(from 2024-11-01 and from 2018-01-01) are provided with the replication
materials.  \proglang{R}, \pkg{stratification}, \pkg{SamplingStrata},
\pkg{stratifyR}, \pkg{stratbr} and the other packages used are available
from CRAN at \url{https://CRAN.R-project.org/}.

\section*{Competing interests}

Both authors are among the authors of \pkg{SamplingStrata}, and
Giulio Barcaroli is its maintainer.  To limit the influence of this
interest on the comparison, all the partitions were evaluated with a
criterion external to the packages (Section~\ref{sec:design}), and the
univariate methods were given the advantage of the ex post choice of the
stratification variable.

%% ============================================================================

\bibliography{ref}

@Manual{R,
  title        = {\proglang{R}: {A} Language and Environment for Statistical
                  Computing},
  author       = {{\proglang{R} Core Team}},
  organization = {\proglang{R} Foundation for Statistical Computing},
  address      = {Vienna, Austria},
  year         = {2026},
  url          = {https://www.R-project.org/},
}

@Manual{stratification,
  title   = {\pkg{stratification}: Univariate Stratification of Survey
             Populations},
  author  = {Louis-Paul Rivest and Sophie Baillargeon},
  year    = {2022},
  note    = {\proglang{R}~package version~2.2-7},
  doi     = {10.32614/CRAN.package.stratification},
  url     = {https://CRAN.R-project.org/package=stratification},
}

@Manual{SamplingStrata,
  title   = {\pkg{SamplingStrata}: Optimal Stratification of Sampling Frames
             for Multipurpose Sampling Surveys},
  author  = {Giulio Barcaroli and Marco Ballin and Hanjo Odendaal and
             Daniela Pagliuca and Egon Willighagen and Diego Zardetto},
  year    = {2026},
  note    = {\proglang{R}~package version~1.6},
  doi     = {10.32614/CRAN.package.SamplingStrata},
  url     = {https://CRAN.R-project.org/package=SamplingStrata},
}

@Manual{stratifyR,
  title   = {\pkg{stratifyR}: Optimal Stratification of Univariate
             Populations},
  author  = {Karuna G. Reddy and M. G. M. Khan},
  year    = {2026},
  note    = {\proglang{R}~package version~2.1-0},
  doi     = {10.32614/CRAN.package.stratifyR},
  url     = {https://CRAN.R-project.org/package=stratifyR},
}

@Manual{stratbr,
  title   = {\pkg{stratbr}: Optimal Stratification in Stratified Sampling},
  author  = {Jose Brito and Pedro Silva and Tomas Veiga},
  year    = {2017},
  note    = {\proglang{R}~package version~1.2},
  doi     = {10.32614/CRAN.package.stratbr},
  url     = {https://CRAN.R-project.org/package=stratbr},
}

@Manual{stratvns,
  title   = {\pkg{stratvns}: Optimal Stratification in Stratified Sampling},
  author  = {Leonardo {de Lima} and Jose Brito and Pedro Gonzalez and
             Breno Oliveira},
  year    = {2020},
  note    = {\proglang{R}~package version~1.1; archived from CRAN on
             2025-01-26},
  url     = {https://CRAN.R-project.org/package=stratvns},
}

@Manual{optimStrat,
  title   = {\pkg{optimStrat}: Choosing the Sample Strategy},
  author  = {Edgar Bueno},
  year    = {2023},
  note    = {\proglang{R}~package version~2.4},
  doi     = {10.32614/CRAN.package.optimStrat},
  url     = {https://CRAN.R-project.org/package=optimStrat},
}

@Manual{AutoStrataK,
  title   = {\pkg{AutoStrataK}: Automatic Optimal Stratification for Survey
             Sampling},
  author  = {Khalid Islam},
  year    = {2026},
  note    = {\proglang{R}~package version~0.1.4},
  doi     = {10.32614/CRAN.package.AutoStrataK},
  url     = {https://CRAN.R-project.org/package=AutoStrataK},
}

@Manual{GA4Stratification,
  title   = {\pkg{GA4Stratification}: A Genetic Algorithm Approach to
             Determine Stratum Boundaries and Sample Sizes of Each Stratum
             in Stratified Sampling},
  author  = {Sebnem Er and Timur Keskinturk and Charlie Daly},
  year    = {2012},
  note    = {\proglang{R}~package version~1.0; archived from CRAN on
             2017-12-19},
  url     = {https://CRAN.R-project.org/package=GA4Stratification},
}

@Manual{optimall,
  title   = {\pkg{optimall}: Allocate Samples Among Strata},
  author  = {Jasper Yang and Pamela Shaw},
  year    = {2026},
  note    = {\proglang{R}~package version~1.4.0},
  doi     = {10.32614/CRAN.package.optimall},
  url     = {https://CRAN.R-project.org/package=optimall},
}

@Manual{stratallo,
  title   = {\pkg{stratallo}: Optimum Sample Allocation in Stratified
             Sampling},
  author  = {Wojciech W{\'o}jciak},
  year    = {2026},
  note    = {\proglang{R}~package version~3.0.1},
  doi     = {10.32614/CRAN.package.stratallo},
  url     = {https://CRAN.R-project.org/package=stratallo},
}

@Manual{R2BEAT,
  title   = {\pkg{R2BEAT}: Multistage Sampling Allocation and Sample
             Selection},
  author  = {Andrea Fasulo and Giulio Barcaroli and Stefano Falorsi and
             Alessio Guandalini and Daniela Pagliuca and
             Marco Dionisio Terribili},
  year    = {2023},
  note    = {\proglang{R}~package version~1.0.5},
  doi     = {10.32614/CRAN.package.R2BEAT},
  url     = {https://CRAN.R-project.org/package=R2BEAT},
}

@Manual{PracTools,
  title   = {\pkg{PracTools}: Designing and Weighting Survey Samples},
  author  = {Richard Valliant and George Zipf},
  year    = {2026},
  note    = {\proglang{R}~package version~1.8},
  doi     = {10.32614/CRAN.package.PracTools},
  url     = {https://CRAN.R-project.org/package=PracTools},
}

@Manual{cranlogs,
  title   = {\pkg{cranlogs}: Download Logs from the \proglang{RStudio}
             \proglang{CRAN} Mirror},
  author  = {G{\'a}bor Cs{\'a}rdi},
  year    = {2019},
  note    = {\proglang{R}~package version~2.1.1},
  doi     = {10.32614/CRAN.package.cranlogs},
  url     = {https://CRAN.R-project.org/package=cranlogs},
}

@Article{Barcaroli2014,
  author  = {Giulio Barcaroli},
  title   = {\pkg{SamplingStrata}: An \proglang{R} Package for the
             Optimization of Stratified Sampling},
  journal = {Journal of Statistical Software},
  year    = {2014},
  volume  = {61},
  number  = {4},
  pages   = {1--24},
  doi     = {10.18637/jss.v061.i04},
}

@Article{BallinBarcaroli2013,
  author  = {Marco Ballin and Giulio Barcaroli},
  title   = {Joint Determination of Optimal Stratification and Sample
             Allocation Using Genetic Algorithm},
  journal = {Survey Methodology},
  year    = {2013},
  volume  = {39},
  number  = {2},
  pages   = {369--393},
}

@Misc{BallinBarcaroli2020,
  author        = {Marco Ballin and Giulio Barcaroli},
  title         = {\proglang{R} Package \pkg{SamplingStrata}: New Developments
                   and Extension to Spatial Sampling},
  year          = {2020},
  eprint        = {2004.09366},
  archiveprefix = {arXiv},
  primaryclass  = {stat.ME},
  doi           = {10.48550/arXiv.2004.09366},
  howpublished  = {arXiv:2004.09366 [stat.ME]},
}

@Article{BaillargeonRivest2009,
  author  = {Sophie Baillargeon and Louis-Paul Rivest},
  title   = {A General Algorithm for Univariate Stratification},
  journal = {International Statistical Review},
  year    = {2009},
  volume  = {77},
  number  = {3},
  pages   = {331--344},
  doi     = {10.1111/j.1751-5823.2009.00093.x},
}

@Article{BaillargeonRivest2011,
  author  = {Sophie Baillargeon and Louis-Paul Rivest},
  title   = {The Construction of Stratified Designs in \proglang{R} with
             the Package \pkg{stratification}},
  journal = {Survey Methodology},
  year    = {2011},
  volume  = {37},
  number  = {1},
  pages   = {53--65},
}

@Article{Rivest2002,
  author  = {Louis-Paul Rivest},
  title   = {A Generalization of the {Lavall\'{e}e} and {Hidiroglou}
             Algorithm for Stratification in Business Surveys},
  journal = {Survey Methodology},
  year    = {2002},
  volume  = {28},
  number  = {2},
  pages   = {191--198},
}

@Article{Kozak2004,
  author  = {Marcin Kozak},
  title   = {Optimal Stratification Using Random Search Method in
             Agricultural Surveys},
  journal = {Statistics in Transition},
  year    = {2004},
  volume  = {6},
  number  = {5},
  pages   = {797--806},
}

@Article{Bethel1989,
  author  = {James Bethel},
  title   = {Sample Allocation in Multivariate Surveys},
  journal = {Survey Methodology},
  year    = {1989},
  volume  = {15},
  number  = {1},
  pages   = {47--57},
}

@InProceedings{Chromy1987,
  author    = {James R. Chromy},
  title     = {Design Optimization with Multiple Objectives},
  booktitle = {Proceedings of the Section on Survey Research Methods},
  publisher = {American Statistical Association},
  year      = {1987},
  pages     = {194--199},
}

@Article{DaleniusHodges1959,
  author  = {Tore Dalenius and Joseph L. Hodges},
  title   = {Minimum Variance Stratification},
  journal = {Journal of the American Statistical Association},
  year    = {1959},
  volume  = {54},
  number  = {285},
  pages   = {88--101},
  doi     = {10.1080/01621459.1959.10501501},
}

@Article{GunningHorgan2004,
  author  = {P. Gunning and J. M. Horgan},
  title   = {A New Algorithm for the Construction of Stratum Boundaries
             in Skewed Populations},
  journal = {Survey Methodology},
  year    = {2004},
  volume  = {30},
  number  = {2},
  pages   = {159--166},
}

@Article{LavalleeHidiroglou1988,
  author  = {Pierre Lavall\'{e}e and Michael A. Hidiroglou},
  title   = {On the Stratification of Skewed Populations},
  journal = {Survey Methodology},
  year    = {1988},
  volume  = {14},
  number  = {1},
  pages   = {33--43},
}

@Article{Sethi1963,
  author  = {V. K. Sethi},
  title   = {A Note on Optimum Stratification of Populations for Estimating
             the Population Means},
  journal = {Australian Journal of Statistics},
  year    = {1963},
  volume  = {5},
  number  = {1},
  pages   = {20--33},
  doi     = {10.1111/j.1467-842X.1963.tb00134.x},
}

@Article{KhanNandAhmad2008,
  author  = {Mohammad G. M. Khan and Niraj Nand and Nesar Ahmad},
  title   = {Determining the Optimum Strata Boundary Points Using Dynamic
             Programming},
  journal = {Survey Methodology},
  year    = {2008},
  volume  = {34},
  number  = {2},
  pages   = {205--214},
}

@Article{ReddyKhan2020,
  author  = {Karuna G. Reddy and M. G. M. Khan},
  title   = {\pkg{stratifyR}: An \proglang{R} Package for Optimal
             Stratification and Sample Allocation for Univariate Populations},
  journal = {Australian \& New Zealand Journal of Statistics},
  year    = {2020},
  volume  = {62},
  number  = {3},
  pages   = {383--405},
  doi     = {10.1111/anzs.12301},
}

@Article{Brito2015,
  author  = {Jos{\'e} Andr{\'e} de Moura Brito and Pedro Luis do Nascimento
             Silva and Gustavo Silva Semaan and Nelson Maculan},
  title   = {Integer Programming Formulations Applied to Optimal Allocation
             in Stratified Sampling},
  journal = {Survey Methodology},
  year    = {2015},
  volume  = {41},
  number  = {2},
  pages   = {427--442},
}

@Article{Brito2019,
  author  = {Jos{\'e} Andr{\'e} de Moura Brito and Tom{\'a}s Moura da Veiga
             and Pedro Luis do Nascimento Silva},
  title   = {An Optimisation Algorithm Applied to the One-Dimensional
             Stratification Problem},
  journal = {Survey Methodology},
  year    = {2019},
  volume  = {45},
  number  = {2},
  pages   = {295--315},
}

@Article{Brito2021,
  author  = {Jos{\'e} Andr{\'e} Brito and Leonardo {de Lima} and
             Pedro Henrique Gonz{\'a}lez and Breno Oliveira and
             Nelson Maculan},
  title   = {Heuristic Approach Applied to the Optimum Stratification
             Problem},
  journal = {RAIRO -- Operations Research},
  year    = {2021},
  volume  = {55},
  number  = {2},
  pages   = {979--996},
  doi     = {10.1051/ro/2021051},
}

@Article{GoncalvesResende2011,
  author  = {Jos{\'e} Fernando Gon{\c{c}}alves and Mauricio G. C. Resende},
  title   = {Biased Random-Key Genetic Algorithms for Combinatorial
             Optimization},
  journal = {Journal of Heuristics},
  year    = {2011},
  volume  = {17},
  number  = {5},
  pages   = {487--525},
  doi     = {10.1007/s10732-010-9143-1},
}

@Article{HansenMladenovic2001,
  author  = {Pierre Hansen and Nenad Mladenovi{\'c}},
  title   = {Variable Neighborhood Search: Principles and Applications},
  journal = {European Journal of Operational Research},
  year    = {2001},
  volume  = {130},
  number  = {3},
  pages   = {449--467},
  doi     = {10.1016/S0377-2217(00)00100-4},
}

@Article{KeskinturkEr2007,
  author  = {Timur Keskint{\"u}rk and {\c{S}}ebnem Er},
  title   = {A Genetic Algorithm Approach to Determine Stratum Boundaries
             and Sample Sizes of Each Stratum in Stratified Sampling},
  journal = {Computational Statistics \& Data Analysis},
  year    = {2007},
  volume  = {52},
  number  = {1},
  pages   = {53--67},
  doi     = {10.1016/j.csda.2007.03.026},
}

@Book{Cochran1977,
  author    = {William G. Cochran},
  title     = {Sampling Techniques},
  edition   = {3rd},
  publisher = {John Wiley \& Sons},
  address   = {New York},
  year      = {1977},
}

@InProceedings{Miller2012,
  author    = {Eric Miller},
  title     = {Computing Optimal Strata Bounds Using Dynamic Programming},
  booktitle = {Stata Conference 2012},
  address   = {San Diego},
  year      = {2012},
  note      = {Stata Users Group, RePEc:boc:scon12:7},
  url       = {https://www.stata.com/meeting/sandiego12/materials/sd12_miller.pdf},
}

@Article{deGruijter2015,
  author  = {Jaap J. {de Gruijter} and Budiman Minasny and
             Alex B. McBratney},
  title   = {Optimizing Stratification and Allocation for Design-Based
             Estimation of Spatial Means Using Predictions with Error},
  journal = {Journal of Survey Statistics and Methodology},
  year    = {2015},
  volume  = {3},
  number  = {1},
  pages   = {19--42},
  doi     = {10.1093/jssam/smu024},
}

@Article{OLuing2019,
  author  = {Mervyn O'Luing and Steven Prestwich and S. Armagan Tarim},
  title   = {A Grouping Genetic Algorithm for Joint Stratification and
             Sample Allocation Designs},
  journal = {Survey Methodology},
  year    = {2019},
  volume  = {45},
  number  = {3},
  pages   = {513--531},
}

@Manual{genalg,
  title   = {\pkg{genalg}: \proglang{R} Based Genetic Algorithm},
  author  = {Egon Willighagen and Michel Ballings},
  year    = {2022},
  note    = {\proglang{R}~package version~0.2.1},
  doi     = {10.32614/CRAN.package.genalg},
  url     = {https://CRAN.R-project.org/package=genalg},
}

@Manual{shiny,
  title   = {\pkg{shiny}: Web Application Framework for \proglang{R}},
  author  = {Winston Chang and Joe Cheng and J. J. Allaire and Carson Sievert
             and Barret Schloerke and Garrick Aden-Buie and Yihui Xie and
             Jeff Allen and Jonathan McPherson and Alan Dipert and
             Barbara Borges},
  year    = {2026},
  note    = {\proglang{R}~package version~1.15.0},
  doi     = {10.32614/CRAN.package.shiny},
  url     = {https://CRAN.R-project.org/package=shiny},
}

@Manual{Rglpk,
  title   = {\pkg{Rglpk}: \proglang{R}/\proglang{GNU} Linear Programming Kit
             Interface},
  author  = {Stefan Theussl and Kurt Hornik},
  year    = {2024},
  note    = {\proglang{R}~package version~0.6-5.1},
  doi     = {10.32614/CRAN.package.Rglpk},
  url     = {https://CRAN.R-project.org/package=Rglpk},
}

@Manual{snowfall,
  title   = {\pkg{snowfall}: Easier Cluster Computing (Based on \pkg{snow})},
  author  = {Jochen Knaus},
  year    = {2023},
  note    = {\proglang{R}~package version~1.84-6.3},
  doi     = {10.32614/CRAN.package.snowfall},
  url     = {https://CRAN.R-project.org/package=snowfall},
}

@Manual{MultAlloc,
  title   = {\pkg{MultAlloc}: Optimal Allocation in Stratified Sampling},
  author  = {Jose Brito and Pedro Silva and Nelson Maculan and Gustavo Semaan},
  year    = {2015},
  note    = {\proglang{R}~package version~1.2; archived from CRAN on
             2025-01-26},
  url     = {https://CRAN.R-project.org/package=MultAlloc},
}

@Manual{RcmdrPluginsampling,
  title   = {\pkg{RcmdrPlugin.sampling}: Tools for Sampling in Official
             Statistical Surveys},
  author  = {Susie Jentoft and Johan Heldal},
  year    = {2013},
  note    = {\proglang{R}~package version~1.1; archived from CRAN on
             2022-06-20},
  url     = {https://CRAN.R-project.org/package=RcmdrPlugin.sampling},
}

@Manual{spcosa,
  title   = {\pkg{spcosa}: Spatial Coverage Sampling and Random Sampling from
             Compact Geographical Strata},
  author  = {Dennis Walvoort and Dick Brus and Jaap {de Gruijter}},
  year    = {2025},
  note    = {\proglang{R}~package version~0.4-6},
  doi     = {10.32614/CRAN.package.spcosa},
  url     = {https://CRAN.R-project.org/package=spcosa},
}

@Manual{rassta,
  title   = {\pkg{rassta}: Raster-Based Spatial Stratification Algorithms},
  author  = {Bryan A. Fuentes and Minerva J. Dorantes and John R. Tipton},
  year    = {2024},
  note    = {\proglang{R}~package version~1.0.6},
  doi     = {10.32614/CRAN.package.rassta},
  url     = {https://CRAN.R-project.org/package=rassta},
}

@Manual{sgsR,
  title   = {\pkg{sgsR}: Structurally Guided Sampling},
  author  = {Tristan R. H. Goodbody and Nicholas C. Coops and Martin Queinnec},
  year    = {2025},
  note    = {\proglang{R}~package version~1.5.0},
  doi     = {10.32614/CRAN.package.sgsR},
  url     = {https://CRAN.R-project.org/package=sgsR},
}

\end{document}